\documentclass[10pt,aps,prd,preprintnumbers,showpacs,nofootinbib,notitlepage,twocolumn,superscriptaddress]{revtex4-1}

\usepackage{amsmath, amssymb,braket}
\usepackage[dvipsnames]{xcolor}
\usepackage{color}
\usepackage{listings}
\usepackage{float}
\usepackage{graphicx}
\usepackage{natbib}
\usepackage{adjustbox}
\usepackage{xspace}
\usepackage{lipsum}
\usepackage{tikz}
\usetikzlibrary{shapes,arrows}
\usepackage[compat=1.1.0]{tikz-feynman}
\usepackage[colorlinks=true
,urlcolor=blue
,anchorcolor=blue
,citecolor=blue
,filecolor=blue
,linkcolor=red
,menucolor=blue
,hyperfootnotes=false,
,linktocpage=true
,pdfproducer=medialab
,pdfa=true
]{hyperref}
\usepackage{fontawesome}

\lstdefinestyle{python}{
  language=Python,
  basicstyle=\small\ttfamily,
  keywordstyle=\color{MidnightBlue}\bfseries,
  stringstyle=\color{BrickRed},
  commentstyle=\color{OliveGreen}\itshape,
  showstringspaces=false,
  breaklines=true,
  frame=single,
  rulecolor=\color{black!30},
  backgroundcolor=\color{black!3},
  xleftmargin=2pt,
  xrightmargin=2pt,
  aboveskip=6pt,
  belowskip=6pt,
  morekeywords={self,as},
  columns=flexible,
}

\newcommand\orcid[1]{\href{http://orcid.org/#1}{\adjustbox{trim={-.15\width} {0\height} {-.15\width} {0\height},clip}{\includegraphics[height=10pt]{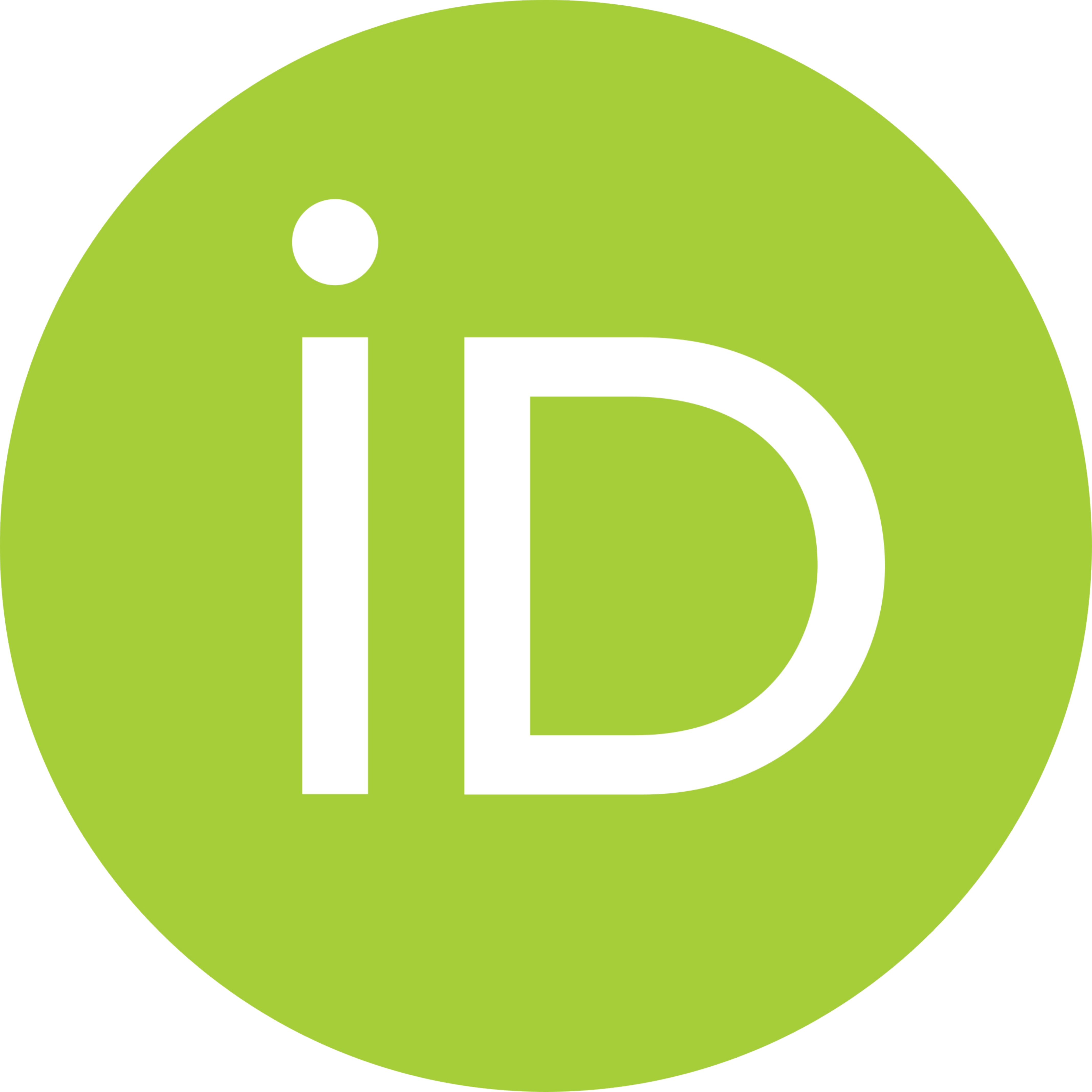}}}}
\newcommand{\githubmaster}{\href{https://github.com/wenzerq/ExoCLASS-DH}{\faGithub}\xspace}

\def\CLASS{\textsc{CLASS}\xspace}
\def\DH{\textsc{DarkHistory}\xspace}
\def\ExoCLASS{\textsc{ExoCLASS}\xspace}
\def\DarkAges{\textsc{DarkAges}\xspace}

\defcitealias{paperI}{Paper~I}
\defcitealias{paperIII}{Paper~III}

\begin{document}
%%%%%%%%%%%%%%%%%%%%%%%%%%%%%%%%%%%%%%%%%%%%%%%%%%%%%%%%%%%%%%%%%
%%%%%%%%%%%%%%%%%%%%%%%%%%%%%%%%%%%%%%%%%%%%%%%%%%%%%%%%%%%%%%%%%

\title{A unified framework for exotic injections on the cosmic microwave background II. Computing CMB anisotropies and spectral distortions with \textsc{ExoCLASS-DH}}

\preprint{MIT-CTP/6163}
\preprint{CERN-TH-2026-310}
\author{Wenzer Qin\orcid{0000-0001-7849-6585}}
\affiliation{Center for Cosmology and Particle Physics, Department of Physics, New York University, New York, NY 10003, USA}
\author{Vivian Poulin\orcid{0000-0002-9117-5257}}
\affiliation{Laboratoire Univers \& Particules de Montpellier (LUPM), CNRS \& Universit\'e de Montpellier (UMR-5299), Place Eug\`ene Bataillon, F-34095 Montpellier Cedex 05, France}
\affiliation{Theoretical Physics Department, CERN, CH-1211 Geneva 23, Switzerland}
\author{Tracy R.~Slatyer\orcid{0000-0001-9699-9047}}
\affiliation{Center for Theoretical Physics -- a Leinweber Institute, Massachusetts Institute of Technology, Cambridge, MA 02139, USA}
\begin{abstract}
    \noindent
    This article is the second in a series developing a unified framework for predicting the effects of exotic energy injection on cosmic microwave background (CMB) anisotropies and spectral distortions.  
    We present \textsc{ExoCLASS-DH}, a publicly available code that consistently propagates injections of general redshift-dependent electron and photon injection spectra into the global thermal history, CMB anisotropies, and spectral distortions.  
    The implementation provides two complementary modes: a ``full" interface that couples \CLASS to \DH in a two-pass calculation and a ``fast" interface that instead uses new \DH-based transfer functions for energy deposition and the residual non-Compton-$y$ spectral distortion, while \CLASS evolves the thermodynamic history and computes the associated $\mu$- and $y$-type distortion.
    The latter retains the dependence of heating on the evolving plasma while reducing the runtime to a few seconds. 
    Combined with the post-reionization propagation developed in the first paper of this series, the framework covers the full redshift range relevant to the observable distortion.  We validate the fast calculation against the full interface for dark-matter decay and annihilation into $e^+e^-$ and $\gamma\gamma$.  
    By contrast, existing tools in CLASS omit the post-recombination distortion and in particular the residual non-$y$ distortion in this epoch, which can dominate the exotic signal over part of the spectrum.
    The fast interface therefore provides an inference-ready calculation of both CMB observables for general exotic energy-injection scenarios and is used for the forecasts presented in the third paper of this series. \textsc{ExoCLASS-DH} is publicly available on GitHub~\githubmaster.
\end{abstract}

\maketitle

%%%%%%%%%%%%%%%%%%%%%%
\section{Introduction}
%%%%%%%%%%%%%%%%%%%%%%

Many well-motivated models for dark matter predict exotic energy injection into the cosmic medium.  Residual annihilations or the decay of a long-lived dark-matter component can release energetic electrons, positrons, and photons.
\footnote{Other stable particles may also be injected, but neutrinos in our energy range of interest for this paper free-stream in the post-recombination epoch, and the branching ratio to (anti)protons and (anti)nuclei is typically small, so, following the convention of past works using \DH~\cite{Liu:2019bbm,Liu:2020wqz,Liu:2023nct,Xu:2024vdn}, we focus on photons and $e^+e^-$ pairs.}
Electromagnetic injection can also arise from compact candidates such as primordial black holes, through Hawking evaporation or accretion \cite{AliHaimoud:2016mbv,Stocker:2018avm}, and from the conversion of dark-sector particles into photons \cite{McDermott:2019lch,Caputo:2020bdy,Witte:2020rvb}.  These are examples of a much broader class of redshift- and energy-dependent injection histories rather than an exhaustive list of models.

Once the injected particles cool, the deposited energy changes the ionization fraction and matter temperature.  The resulting signatures in cosmic microwave background (CMB) temperature and polarization anisotropies were established in early studies of decaying and annihilating particles \cite{Chen:2003gz,Padmanabhan:2005es,Zhang:2007zzh,Slatyer:2009yq,Galli:2009zc} and subsequently developed into increasingly general treatments of energy deposition and CMB constraints \cite{Finkbeiner:2011dx,Slatyer:2012yq,Galli:2013dna,Slatyer:2015jla,Slatyer:2015kla,Slatyer:2016qyl,Poulin:2016anj,Acharya:2019uba,Cang:2020exa,Xu:2024vdn}.  At lower redshift, the same changes to the thermal and ionization histories can affect reionization, the global 21-cm signal, the Lyman-$\alpha$ forest, and the formation of the first stars (e.g.~\cite{Diamanti:2013bia,Evoli:2014pva,Lopez-Honorez:2016sur,Liu:2016cnk,Liu:2018uzy,Liu:2020wqz, Qin:2023kkk,Biermann:2006bu,Stasielak:2006br,Ripamonti:2006gr,Ascasibar:2006pf,Schon:2014xoa,Facchinetti:2023slb,Sun:2023acy}).

Energy that is not deposited promptly also changes the cosmological photon spectrum~\cite{Cyr:2026pic}.  The associated spectral distortions have been studied using Green's functions for heating and photon injection \cite{Chluba:2013vsa,Chluba:2015hma}, and for specific processes including dark-matter scattering, photon injection from decays, and particle-production cascades induced by the injection of high-energy particles \cite{Ali-Haimoud:2015pwa,Bolliet:2020ofj,Acharya:2018iwh}.  In particular, such high-energy cascades generically produce residual spectral structure beyond the usual $\mu$- and $y$-type templates \cite{Acharya:2018iwh,Liu:2023nct}.  CMB anisotropies and spectral distortions therefore provide complementary views of the same exotic energy-injection history \cite{Poulin:2016anj,Lucca:2019rxf,Fu:2020wkq,Acharya:2019uba,Bolliet:2020ofj}.

Predicting the CMB signatures of exotic energy injection is a multistage numerical problem.  An injected spectrum of electrons and photons must first be propagated through a series of interactions that can produce a cascade of secondary particles.  The deposited power then modifies the ionization and matter-temperature histories, while the surviving and secondary photons generate a frequency-dependent spectral distortion.  Finally, the modified thermal history must be propagated through the cosmological perturbation equations to obtain the CMB anisotropies.  A calculation that stops at the deposition history or at the photon spectrum cannot by itself provide all of these observables.

The necessary ingredients exist in complementary public codes.  \CLASS evolves the cosmological background, thermodynamics, and perturbations and computes CMB anisotropies and standard spectral-distortion sources \cite{Blas:2011rf,Lucca:2019rxf}.  \ExoCLASS extends the \CLASS thermodynamics module to model general electromagnetic energy injections using precomputed deposition efficiencies \cite{Stocker:2018avm}.  \DH performs the more detailed cascade calculation in the redshift range $z \lesssim 3000$, including low-energy atomic processes and backreaction on the gas, and returns both the thermal history and the associated photon distortion \cite{Liu:2019bbm,Liu:2023fgu,Liu:2023nct}.  These capabilities have not previously been connected in a single public code: \DH does not evolve cosmological perturbations, whereas the existing \ExoCLASS treatment does not include the residual, frequency-dependent spectral distortion produced by the cascade.

In this work we bring these tools together to build a numerical architecture for fast computation of the full spectral distortion, together with the accompanying modifications to the CMB anisotropies and thermal history. 
Directly evaluating \DH provides the most complete post-recombination calculation available in this framework (for redshifts $4 \lesssim 1 + z \lesssim 3000$), but is too expensive to repeat throughout a parameter scan.  Precomputed response functions are much faster, but their accuracy depends on the degree to which the problem is linear in the energy injection, and on the thermal background used to construct them.  In particular, the heating contribution cannot in general be treated independently of the evolving free-electron fraction and matter temperature.  A useful implementation must retain a direct calculation as a reference, isolate the pieces that can safely be tabulated, and pass all remaining quantities consistently to \CLASS.

We implement this strategy in two stages within a combined code, which we call \textsc{ExoCLASS-DH}.  Our \emph{full interface} runs \CLASS and \DH as a coupled two-pass calculation: \CLASS supplies the high-redshift spectral-distortion initial condition, \DH evolves the cascade and thermal history through recombination and the post-recombination epoch, and \CLASS then recomputes the perturbations and anisotropies using the returned history.  This mode contains the fewest approximations and provides the validation standard.  Our \emph{fast interface} instead uses new \DH-based transfer functions for ionization, excitation, heating, and the residual non-$y$ distortion.  The thermodynamic equations and the heating distortion are still evaluated inside \CLASS, preserving their dependence on the evolving background.  This organization reduces the evaluation time to approximately that of \CLASS while adding the cascade-induced spectral information absent from the \ExoCLASS calculation, which includes only the $\mu$- and $y$-type distortions and the thermal residual of the intermediate $\mu$--$y$ era \cite{Khatri:2012tw,Chluba:2013vsa}, i.e.\ the partial-thermalization response projected onto principal components \cite{Chluba:2013pya,Lucca:2019rxf}.

This implementation paper is the second part of a three-paper program. \citetalias{paperI} develops the explicit propagation required to follow the particle production cascade to redshifts below $1+z=4$; \DH stops its calculation at $1+z=4$ and one of its key internal assumptions (on the prompt cooling of $e^+e^-$) breaks down at redshifts below this point.  In the current work we describe the interfaces between \CLASS and \DH, construct the necessary pre-computed transfer functions, and validate the fast pipeline against the full one. \citetalias{paperIII} uses the resulting inference-ready framework, which incorporates the low-redshift module of \citetalias{paperI}, for joint anisotropy and spectral-distortion forecasts.  The three papers thus separate the low-redshift propagation problem, the implementation and validation problem, and the application to sensitivity forecasts.

We validate the two interfaces using dark-matter decay and annihilation into either $e^+e^-$ or $\gamma\gamma$, comparing the fast and direct predictions over a broad range of masses and injection histories \cite{Liu:2023nct}.  These benchmarks probe distinct cascade energies and scalings of the energy injection with redshift.  Since the code accepts general redshift-dependent electron and photon injection spectra, the decay and annihilation models are illustrative examples that we use for validation, rather than restrictions on the applicability of our framework. 
Production of unstable Standard Model particles (e.g.~quarks or gauge bosons) which promptly decay into stable states can be translated into injections of $e^+e^-$ pairs and photons and hence into observable signals, in the same way that this is done in \DH.

Section~\ref{sec:class_sd} reviews the spectral-distortion treatment in \CLASS and presents our calculation of the thermal $y$ signal and its extension to low redshift.  Section~\ref{sec:full} presents the full interface, Sec.~\ref{sec:fast} develops the transfer-function construction needed for the fast interface, and Sec.~\ref{sec:results} compares the full, fast, and $\mu$/$y$-only \ExoCLASS predictions.  Additional validation tests and practical examples are given in the appendices.
Throughout this work, we use natural units where $c=\hbar=k_\mathrm{B}=1$.

%%%%%%%%%%%%%%%%%%%%%%%%
\section{Spectral distortions in CLASS}
\label{sec:class_sd}
%%%%%%%%%%%%%%%%%%%%%%%%

We first summarize the spectral-distortion calculation in \CLASS and the modifications needed to follow exotic energy injection through recombination and down to low redshift. These physical ingredients are independent of how the particle-production cascade and thermodynamic histories are obtained. We do not discuss in this section the non-thermal contribution to the spectral distortion computed with \DH (details may be found in Ref.~\cite{Liu:2023nct}), which corresponds to the redshift range $4 < 1 + z < 3000$; we will use \DH to compute this term.  The full and fast interfaces described in Secs.~\ref{sec:full} and \ref{sec:fast} provide two numerical realizations of this calculation.

%%%%%%
\subsection{CLASS treatment of high-redshift distortions}
\label{sec:class_high_z}

The spectral-distortion module of \CLASS describes the response of the thermal plasma to an energy-release history.  Following the Green’s function approach from Refs.~\cite{Chluba:2013vsa,Chluba:2015hma}, the thermal contribution can be written schematically as
\begin{equation}
 \begin{aligned}
  \Delta I_\nu^{\rm \CLASS}(\nu,z)
&= \int_z^\infty dz'\,
  \frac{dQ(z')/dz'}{\rho_{\rm CMB}(z')}\,
  \mathcal{G}_{\rm th}(\nu,z'),\\
    \mathcal{G}_{\rm th}(\nu,z)
    &= \frac{J_g(z)}{4}G(\nu)+1.401J_\mu(z)M(\nu)\\
    &\quad +\frac{J_y(z)}{4}Y(\nu)+R(\nu,z).
 \end{aligned}
    \label{eq:class_green_function}
\end{equation}
Here $\Delta I_\nu$ is the change in specific intensity relative to the unperturbed CMB blackbody.  We express frequencies $\nu$ and intensities in terms of their values redshifted to the present day; $z$ is the lower redshift limit of the accumulated signal, and $z'$ is the energy-release redshift.  The quantity $\rho_{\rm CMB}(z')$ is the background CMB energy density.  We define the energy-release history per unit redshift by $dQ/dz'\equiv n_B\dot Q/[(1+z')H(z')]$, where $\dot Q$ is the net heating rate per baryon, as in \citetalias{paperI}, $n_B$ is the physical baryon number density, and $H$ is the Hubble rate.
With this convention, positive $dQ/dz'$ denotes heating and negative values denote cooling. 
The thermalization Green's function $\mathcal{G}_{\rm th}(\nu,z')$ is the distortion observed today when energy is released at $z'$, normalized per unit fractional increase of the CMB energy density, $\Delta\rho_{\rm CMB}/\rho_{\rm CMB}=dQ/\rho_{\rm CMB}$.

The templates $G$, $M$, and $Y$ describe, respectively, the response to a unit fractional temperature shift $g=\Delta T/T_{\rm CMB}$, a unit dimensionless chemical potential $\mu$, and a unit Compton parameter $y$, at linear order.  The branching ratios $J_a$, with $a\in\{g,\mu,y\}$, describe the corresponding energy-release fractions.  The factors $1/4$, $1.401$, and $1/4$ convert these fractions into the conventional amplitudes, since $\Delta\rho_{\rm CMB}/\rho_{\rm CMB}=4g$, $\mu/1.401$, or $4y$ for the respective templates.  The function $R(\nu,z)$ is the residual specific-intensity response per unit fractional energy release not captured by these three templates \cite{Chluba:2013vsa,Lucca:2019rxf}.  The heating history includes the standard sources selected by the user, such as adiabatic cooling and acoustic dissipation, together with the heat deposited by any exotic injection.  This factorization separates the model-dependent heating history from the thermal response of the photon bath.

\CLASS provides several prescriptions for the branching ratios~\cite{Lucca:2019rxf}. In its most detailed, \texttt{exact} option, the tabulated thermalization Green's function is projected onto $G$, $M$, and $Y$ over the frequency channels and noise curve of a specified experiment.  The remaining thermal residual can then be expanded in experiment-dependent principal components \cite{Chluba:2013pya}, $R(\nu,z)\simeq\sum_k E_k(z)S_k(\nu)$, where $k$ labels the retained modes, $E_k(z)$ gives their redshift-dependent coefficients, and $S_k(\nu)$ gives their spectral shapes.  Thus, the individual $g$, $\mu$, $y$, and residual amplitudes depend on the frequency coverage and weighting used in the projection, although their sum reconstructs the same physical spectrum.  This \CLASS residual should not be confused with the nonthermal cascade residual introduced below: the former is the part of the \emph{thermal} Green's-function response left after projection onto the standard templates, whereas the latter consists of photons produced and propagated explicitly by \DH. 

For all full--fast comparisons in this work, we instead adopt the detector-independent \texttt{sharp\_sharp} prescription.  It assigns all released energy to a temperature shift above the thermalization redshift $z_{\rm th}$, to a $\mu$ distortion between $z_{\mu y}$ and $z_{\rm th}$, and to a $y$ distortion below $z_{\mu y}$:
\begin{equation}
 (J_g,J_\mu,J_y)=
 \begin{cases}
  (1,0,0), & z>z_{\rm th},\\
  (0,1,0), & z_{\mu y}<z<z_{\rm th},\\
  (0,0,1), & z<z_{\mu y},
 \end{cases}
 \label{eq:sharp_sharp}
\end{equation}
where $z_{\mu y}=5\times10^4$, and
\begin{equation}
 \begin{aligned}
 z_{\rm th}={}&1.98\times10^6
 \left(\frac{1-Y_{\rm He}/2}{0.8767}\right)^{-2/5}\\
 &\times\left(\frac{\Omega_b h^2}{0.02225}\right)^{-2/5}
 \left(\frac{T_{\rm CMB}}{2.726\,{\rm K}}\right)^{1/5}.
 \end{aligned}
\end{equation}
Here $Y_{\rm He}$ is the primordial helium mass fraction, $\Omega_b$ is the present baryon density in units of the critical density, $h=H_0/(100\,{\rm km\,s^{-1}\,Mpc^{-1}})$ is the reduced Hubble constant, and $T_{\rm CMB}$ is the present CMB temperature.  The transition redshift $z_{\mu y}$ separates the $\mu$ and $y$ eras in this approximation.

%%%%%%
\subsection{Thermal \texorpdfstring{$y$}{y} distortion from the evolving plasma}
\label{sec:class_exact_y}

At late times, energy deposited as heat in the gas may not be transferred promptly to the CMB.  Some of it remains in the thermal plasma or is lost through adiabatic cooling.  A prescription that identifies the deposited heating power directly with photon heating therefore does not generally reproduce the late-time $y$ distortion.  Instead, the net Compton energy exchange must be evaluated using the evolving matter temperature and free-electron density.

We implement this calculation with the \texttt{exact\_y} option.  In the nonrelativistic, small-distortion limit, the thermal Compton parameter accumulated between redshifts $z_a<z_b$ is
\begin{equation}
 y_{\rm th}(z_a,z_b)=
 \int_{z_a}^{z_b}\frac{dz}{(1+z)H(z)}\,
 \frac{\sigma_T n_e(z)}{m_e}
 \bigl[T_m(z)-T_{\rm CMB}(z)\bigr],
 \label{eq:thermal_y_history}
\end{equation}
where $n_e$ is the physical free-electron number density, $\sigma_T$ is the Thomson cross section, $m_e$ is the electron mass, and $T_{\rm CMB}(z)=T_{\rm CMB} \times (1+z)$, with $T_{\rm CMB}\equiv T_{\rm CMB}(0)$.  Temperatures are expressed in energy units, consistently with our natural units convention.  This expression includes both heating and cooling of the photons: the integrand is negative when $T_m<T_{\rm CMB}(z)$.

In the \CLASS spectral decomposition, the implementation weights the integrand of Eq.~\eqref{eq:thermal_y_history} by the same $J_y(z)$ used for the other thermalization branches.  For the \texttt{sharp\_sharp} prescription adopted here, this restricts the contribution to the $y$ era, $z<z_{\mu y}$.  Above $z\simeq8050$, the onset of helium recombination, \CLASS does not evolve the baryon temperature and sets $T_b=T_\gamma$, so that this integrand vanishes; there the implementation instead adds the exotic heating rate directly, $\rho_\gamma^{-1}\,dQ_{\rm exo}/dz$. The high-redshift temperature-shift and $\mu$ contributions retain the treatment of Sec.~\ref{sec:class_high_z}.  The name \texttt{exact\_y} refers to computing the Compton integral from the thermodynamic history, and is distinct from the \texttt{exact} branching-ratio prescription discussed there.

By default, previous versions of \CLASS terminate the distortion integration near the end of recombination, at \texttt{sd\_z\_min}$=1020$, treating the subsequent thermal $y$ signal as degenerate with the uncertain astrophysical contribution from reionization and structure formation. Users could instead specify an additional $y$ amplitude to represent this late-time contribution. Here, we aim to predict both the thermal and nonthermal distortions sourced by exotic energy injection after recombination. We therefore extend the integration to low redshift by lowering \texttt{sd\_z\_min}, typically to $0.01$, a numerical cutoff close to the present epoch.  For the comparisons of Sec.~\ref{sec:results}, we choose instead to stop the integration at $1+z=4$, the lower end of the \DH evolution, which does not include the low-redshift contribution of \citetalias{paperI}. The additional physics required for the evolution of the late-time cooling cascade, developed in \citetalias{paperI}, is summarized in Sec.~\ref{sec:low_z}.
This procedure yields the thermal $y$ signal associated with the gas history supplied to \CLASS, including contributions from standard cooling, reionization and photoheating when enabled, and exotic energy injection.

%%%%%%
\subsection{Low-redshift spectral distortions}
\label{sec:low_z}

In \citetalias{paperI}, we presented a new extension to \DH that calculates the CMB spectral distortions sourced by exotic energy injection at low redshifts, $1+z < 4$.
The original \DH calculation covers $4 < 1+z < 3000$ and assumes that electrons cool quickly enough for their cooling cascade to be resolved within a single time step (typically $10^{-3} H(z)^{-1}$ in \DH).
Electron cooling at late times is no longer guaranteed to be fast compared to the Hubble rate, so this assumption breaks down.
The method developed in \citetalias{paperI} addresses this by explicitly propagating the spectra of both electrons and photons across redshift steps, accounting for redshifting, Compton and inverse Compton scattering, pair production, and Coulomb heating.  Precomputed electron energy transfer functions and scaling relations for the inverse Compton spectrum keep the calculation computationally tractable.

This new post-reionization method was validated against \DH's existing treatment by evolving electrons over overlapping redshift ranges, and the results showed good agreement, provided the redshift grid is fine enough to resolve the rapid cooling of the highest-energy electrons.
\citetalias{paperI} also compared the spectral distortions produced at $1+z < 4$ with those generated by \DH at $1+z > 4$ for dark matter decaying to $e^+e^-$ pairs, and found that the post-reionization contribution can be significant for several models.
Studies of future CMB spectral distortion surveys should therefore retain these late contributions when predicting the signal from exotic energy injection.

This post-reionization calculation is implemented as a new module within \DH.  It receives both the continuing exotic injection and the photon spectrum present at $1+z=4$, so it also captures the low-redshift cooling  of photons produced at earlier times.  The late signal contains a thermal $y$ component associated with heating of the gas and a frequency-dependent non-$y$ component from the cascade.  Both are required to complete the spectrum: extending the thermal integral in Sec.~\ref{sec:class_exact_y} alone would omit the latter.  The detailed construction of the corresponding low-redshift lookup tables is given in Sec.~\ref{sec:low_z_tables}.

%%%%%%%%%%%%%%%%%%%%%%%%
\section{Full interface}
\label{sec:full}
\begin{figure*}
    \centering
    \includegraphics[width=1\linewidth]{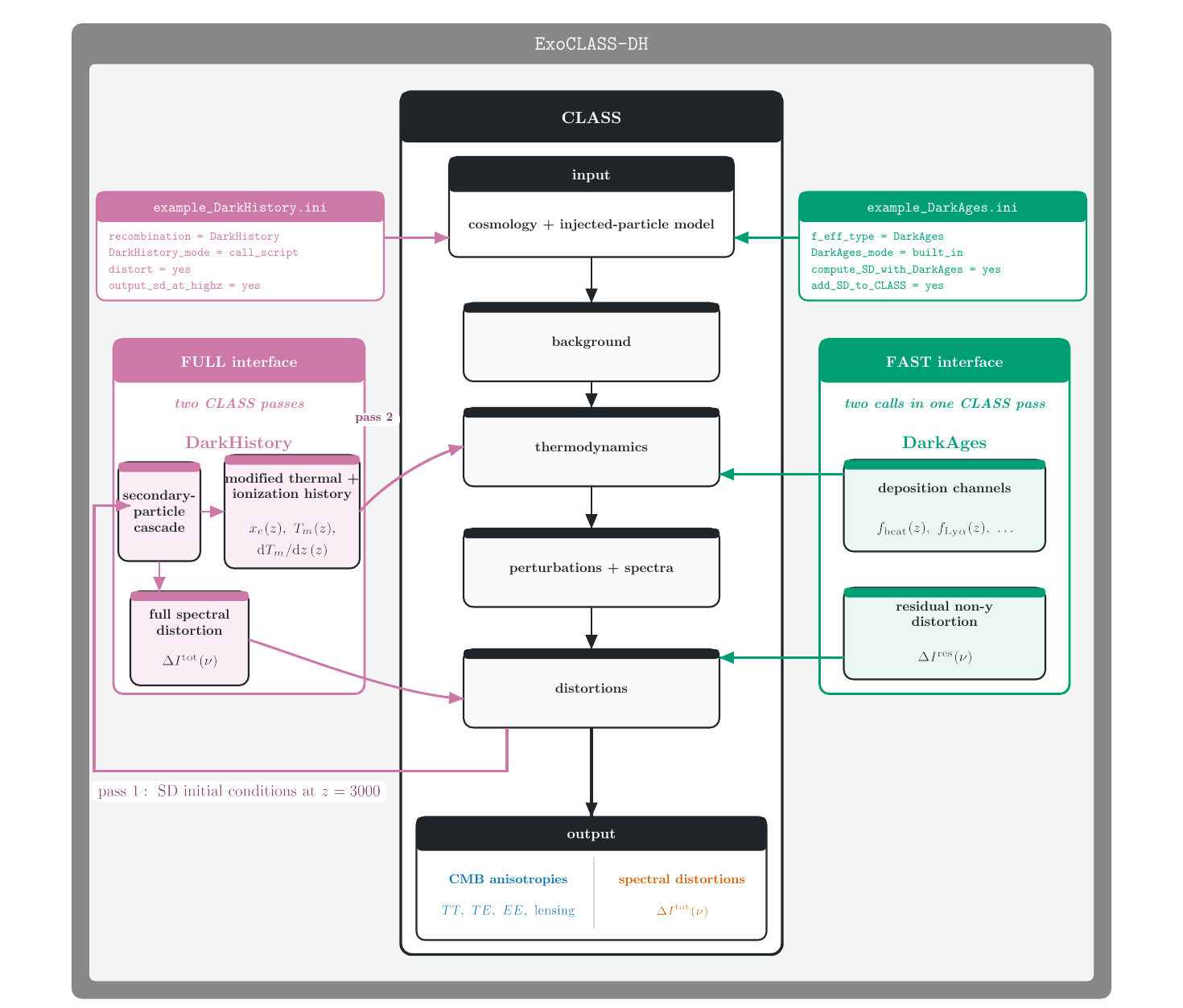}
    \caption{Schematic architecture of \textsc{ExoCLASS-DH}. The shared \CLASS\ pipeline (black) evolves the cosmological and particle-injection inputs through the background, thermodynamics, perturbation, and distortion modules to produce CMB anisotropies and spectral distortions. In the full interface (magenta), a first \CLASS\ pass provides the spectral-distortion initial conditions at $z=3000$ to \DH, whose cascade calculation returns the modified thermal and ionization histories and the total distortion for a second \CLASS\ pass. In the fast interface (green), two \DarkAges\ calls within a single \CLASS\ pass supply the deposition efficiencies and residual non-$y$ distortion. The corresponding \texttt{.ini} files select each interface, and arrows indicate the direction of data flow.}    
    \label{fig:architecture}
\end{figure*}

%%%%%%%%%%%%%%%%%%%%%%%%
The full interface is the most direct realization of the unified calculation.  Figure~\ref{fig:architecture} summarizes the architecture of both the full and the fast interfaces.  Its purpose is to retain the detailed \DH treatment of cooling cascades and atomic processes while using \CLASS to compute the cosmological perturbations and observables.  The interface therefore communicates two different products.  The ionization and matter-temperature histories returned by \DH determine the CMB visibility function and are used by \CLASS to calculate the temperature, polarization, and lensing anisotropies.  The frequency-dependent photon spectrum returned by \DH supplies the post-recombination spectral distortion.  Because both products arise from the same cascade evolution, the full interface also provides the reference against which we validate the approximations of the fast interface in Sec.~\ref{sec:results}.

%%%%%%
\subsection{Two-pass calculation}

When a spectral distortion is requested, the executable performs two successive \CLASS calculations.  During the first pass, \CLASS uses its standard recombination treatment and computes the distortion generated above a configurable handoff redshift.  The default handoff is $1+z=3000$, corresponding to the upper boundary of the \DH evolution.  The resulting spectrum is written to an intermediate file and supplied to \DH as its initial distortion.  This step preserves the standard high-redshift contribution and allows \DH to reprocess the accumulated photons consistently as the Universe evolves to lower redshift.

The interface then calls \DH with the chosen injection spectrum, energy injection rates, and accuracy settings.  \DH evolves the coupled low-energy photon and electron cascades, the atomic populations, the free-electron fraction $x_e(z)$, and the matter temperature $T_m(z)$ over its standard range, $4\leq1+z\leq3000$ \cite{Liu:2019bbm,Liu:2023fgu,Liu:2023nct}.  Backreaction can be retained, so that changes to $x_e$ and $T_m$ modify the subsequent partition of deposited energy.  In the calculations used below, reionization and photoheating are included directly in \DH using the Puchwein model \cite{Puchwein:2018arm}; the independent \CLASS reionization parametrization is disabled in this mode to avoid applying reionization twice.  The post-reionization propagation from $1+z=4$ to the present is supplied separately by the module summarized in Sec.~\ref{sec:low_z} and developed in \citetalias{paperI}.

At the end of the \DH evolution, the interface writes two tables in a format read directly by \CLASS.  The thermodynamic table contains $x_e(z)$, $T_m(z)$, and $dT_m/dz$.  The spectral table contains the evolved photon distortion, including the contribution of the high-redshift spectrum passed to \DH at initialization.  The second \CLASS pass switches its recombination backend to the \DH table: below $1+z=\texttt{high\_rs}$, where \DH solves the thermal evolution, it spline-interpolates the returned thermodynamic quantities, while at higher redshift, where \DH holds $x_e$ and $T_m$ at their standard values, \CLASS evolves them itself including the exotic heating and ionization, with the deposition efficiencies chosen in the \texttt{.ini} file (the \DarkAges tables of Sec.~\ref{sec:fast} in this work).  
All perturbation, transfer, harmonic, and lensing calculations are then repeated using this history.  
If the \ExoCLASS-DH options are set to \texttt{DH\_init\_distort\_component = total} and \texttt{DH\_include\_y\_distortion = yes}, then the distortion module reads the \DH spectrum and uses it as the total result rather than adding it to the first-pass spectrum, since the latter was already propagated as the initial condition; this is generally the setup used to test the fast interface vs the full interface in the rest of this paper, in particular in Sec.~\ref{sec:results}. There also exist options to use \CLASS to calculate the entire contribution from thermal type spectral distortion, see Appendix~\ref{app:tutorial} for details. 
This two-pass construction prevents double counting at the handoff while keeping the high-redshift and post-recombination contributions in a single spectrum.

%%%%%%
\subsection{Execution modes and role in the framework}

The coupling can either call the bundled \DH script during the \CLASS run (\texttt{DarkHistory\_mode = call\_script}) or read previously generated thermodynamic and spectral tables (\texttt{read\_from\_file}).  The first option is the complete end-to-end calculation; the second is useful for reproducibility, diagnostics, and repeated tests with identical \DH output.  In both cases the final public-facing outputs use the standard \CLASS format and can include the thermodynamic history, CMB angular power spectra, matter power spectrum, and spectral distortion in the same run.

The full calculation requires substantially more time than baseline \CLASS because it repeatedly evolves the cooling cascade and, when requested, the multi-level atom and distortion spectrum.  Its runtime ranges from minutes to hours depending on the energy, redshift coverage, and numerical precision.  It is therefore not intended to be evaluated at every point of a Monte Carlo analysis.  Instead, it has two roles in this series: it provides the least compressed prediction available within the framework, and it supplies controlled benchmarks for the transfer functions introduced in Sec.~\ref{sec:fast}.  We test separately that the \DH handoff preserves the standard thermal history in the limit of negligible injection and that the fast calculation reproduces the full \DH spectra across representative decay and annihilation models in Sec.~\ref{sec:results}.  The resulting fast interface is the implementation used for the forecasts of \citetalias{paperIII}.

%%%%%%%%%%%%%%%%%%%%%%%%
\section{Fast interface}
\label{sec:fast}
%%%%%%%%%%%%%%%%%%%%%%%%

The pipeline described in the previous section is accurate but very slow compared to baseline \CLASS (see App.~\ref{app:computational_cost} for timing estimates).  In order to perform statistical analyses involving our spectral distortion forecasts, it is advantageous to have a fast version of the pipeline that can be executed on the same timescale as \CLASS. 

The \ExoCLASS tool \cite{Stocker:2018avm} provides an illustrative example. \ExoCLASS aims to incorporate into \CLASS the effects of exotic energy injections on the ionization and temperature history, allowing computation of the resulting changes to the CMB anisotropies. It relies on lookup tables developed in work that preceded \DH \cite{Slatyer:2015kla}, which describe the power injected into ionization, heating, excitation and continuum photons, as a function of redshift, as a result of the injection of a pair of particles (photon or $e^+e^-$ pair), at a specific energy and injection redshift. These lookup tables typically assume the background ionization and temperature of the gas match what would be found in the absence of energy injection. \ExoCLASS reads in these tables and then performs an integral over the desired distribution of injected particles (with respect to energy and redshift-of-injection), in order to obtain the extra power into ionization and heating at a specific redshift; the resulting terms are then added to the \CLASS evolution equations for the ionization and temperature history at the relevant redshift. 

Because \ExoCLASS has no need to re-compute the processes by which injected particles lose their energy, it can be very fast. However, its validity relies on the linearity of the problem, in the sense that the effect of the full particle injection can be decomposed into the sum of the effects from individual injected particles. This assumption may break down, for example, if earlier particle injections lead to a universe that is much more ionized than was assumed in the computation of the lookup tables; typically this increases the fraction of injected power going into heating (since the main channel for heating is electron-electron scattering, which is enhanced by a higher density of free electrons).

Checking this linearity cannot be done within \ExoCLASS, but can be tested using \DH. Previous studies with \DH found that linearity is usually a good approximation for modifications to the ionization history (and hence the CMB anisotropies) for models that are not already observationally excluded, but there can be significant non-linear effects in the temperature history due to the enhancement of heating by prior ionization mentioned above \cite{Liu:2019bbm}.

We can apply the same approach to spectral distortions: compute a lookup table describing the present-day spectral distortion from particles injected at a given energy and redshift, and then take linear combinations to determine the effect of any desired distribution of injected particles. We will use the full pipeline described in the previous section to validate the assumption of linearity. Because we already know the effects of energy injection on the temperature evolution can be somewhat nonlinear, we will separate the spectral distortion into a $y$-distortion piece arising from increased heating and ionization of the gas, and a residual ``non-$y$'' distortion. The $y$-distortion can be computed directly from the temperature and ionization history in \CLASS, so the spectral distortion functionality in \DH is only needed to compute the (post-recombination) non-$y$ distortion, and this is the contribution we will store in the lookup table.

In the course of creating this lookup table, we will also automatically generate updates to the older lookup tables used in \ExoCLASS (for power into ionization, heating, etc), taking advantage of improvements to the treatment of the relevant physics in \DH. Those earlier lookup tables were also computed assuming no reionization, and hence are by default quite inaccurate below $z \lesssim 10$. We will use a default ionization history that includes the Puchwein reionization model \cite{Puchwein:2018arm}, as a more realistic baseline.

%%%%%%%
\subsection{Constructing the transfer function tables}

The fast interface relies on the linearity of the response of the gas and of the photon spectrum to a small energy injection.  In this regime every observable is a superposition of the responses to monochromatic pair injections at a single redshift, which act as Green's functions.  Following Ref.~\cite{Slatyer:2015kla}, we consider pairs of species $\ell\in\{e^+e^-,\gamma\gamma\}$, with each particle carrying a total energy $E$, injected at a rate $\frac{dR}{dV dt}(z')$ per unit volume and time with a spectrum $\frac{d\bar{N}_\ell}{dE}(E,z')$ of pairs per injection event.  The injected energy is deposited into five channels, labeled by $c$: hydrogen ionization, helium ionization, Lyman-$\alpha$ excitation, heating of the gas, and continuum photons below 10.2~eV that no longer interact with the gas. The deposition efficiency into channel $c$ at redshift $z$ is then
\begin{align}
    f_c(z) ={}& \frac{H(z)(1+z)^3}{\frac{dR}{dV dt}(z)\sum_\ell\int dE\,2E\,\frac{d\bar{N}_\ell}{dE}(E,z)} \nonumber\\
    &\times\int_z^\infty \frac{d\ln(1+z')}{H(z')(1+z')^3}\,\frac{dR}{dV dt}(z') \nonumber\\
    &\times\sum_\ell\int dE\,2E\,T_c^{(\ell)}(z',z,E)\,\frac{d\bar{N}_\ell}{dE}(E,z')\,,
    \label{eq:master_fc}
\end{align}
where $T_c^{(\ell)}(z',z,E)$ is the fraction of the energy injected at $z'$ that is deposited into channel $c$ per unit $\ln(1+z)$ at $z$, and the factors $(1+z)^{-3}$ refer both rates to a comoving volume. Here we have followed the notation of ExoCLASS \cite{Stocker:2018avm} in normalizing the deposited energy to the injected energy in the same timestep (i.e.~the energy injection rate appears in the denominator), but the terms that modify the evolution equations (e.g.~for temperature and ionization) are these $f_c(z)$ efficiency functions multiplied by the same energy injection rate. In other words, if the physical energy injection history is zero at some redshifts, an alternative baseline history can be used simply to define the intermediate quantity $f_c(z)$ if so desired -- the physically relevant quantity is the rate at which energy is deposited into each channel.

To compute the spectral distortion, we split it into the $y$-type component, sourced by the heating of the gas, and a residual non-$y$ part. The $y$-type component is not tabulated, since the heating responds non-linearly to energy injection because prior ionization enhances the heating efficiency.  We found that computing the $y$-distortion in \CLASS from the thermal history evolved with $f_c(z)$ (see below) approximates the full calculation better than tabulating the whole distortion.  The non-$y$ part is tabulated, and its present-day value reads
\begin{align}
    \Delta I^{\text{non-}y}(E_0) ={}& \sum_\ell\int_0^\infty \frac{d\ln(1+z')}{H(z')(1+z')^3}\,\frac{dR}{dV dt}(z') \nonumber\\
    &\times\int dE\,T^{(\ell)}(E_0,z',E)\,\frac{d\bar{N}_\ell}{dE}(E,z')\,,
    \label{eq:master_sd}
\end{align}
where $T^{(\ell)}(E_0,z',E)$ is the present-day intensity at photon energy $E_0$ produced per injected pair and per unit comoving density of injection events.  

Equations~\eqref{eq:master_fc} and \eqref{eq:master_sd} reduce the problem to pre-tabulating $T_c^{(\ell)}$ and $T^{(\ell)}$, which we call the \textit{transfer functions}, on a grid of $(z',E)$; any injection history then follows from performing the integral above.
In practice the integrals run over the support of the tables, $4.4\lesssim1+z'\leq3000$ (extended down to $1+z'\simeq1.1$ by the tables of Sec.~\ref{sec:low_z_tables}), and over kinetic energies of 5~keV--3.4~TeV per injected particle. Energy injected above $z=2000$ is deposited as heat by \CLASS and enters through the thermal Green's function of Eq.~\eqref{eq:class_green_function}, so no nonthermal cascade residual is included from that epoch.

App.~\ref{app:tf_construction} describes how we build these transfer functions from \DH runs, together with updated deposition tables for the \DarkAges module of \CLASS, while App.~\ref{app:lookup_use} explains how the code uses the transfer functions to compute the spectral distortion for decay and annihilation.

To obtain the full spectral distortion in the fast pipeline, we combine the thermal \CLASS spectrum described in Sec.~\ref{sec:class_sd} with the non-$y$ distortion computed using the lookup table.  The high-redshift contribution follows Sec.~\ref{sec:class_high_z}, while the thermal $y$ coefficient is evaluated from the temperature and ionization history using \texttt{exact\_y}, as described in Sec.~\ref{sec:class_exact_y}.  Since this coefficient replaces the heating-based $y$ estimate, no separate copy of that estimate is added to the spectrum.  The standard-cosmology non-$y$ residual, which the lookup table does not contain, is added from a precomputed \DH run without injection, computed with $n_\mathrm{max}=200$ (this parameter controls the number of levels of hydrogen included in the calculation; $n_\mathrm{max}=200$ is sufficient to obtain the correct Standard Model results \cite{Liu:2023fgu}) and with the $y$ distortion excluded (option \texttt{include\_DH\_SMresidual\_distortions}).  The full interface instead evolves the high-redshift spectrum as an initial condition, as described in Sec.~\ref{sec:full}.

%%%%%%%
\subsection{Validating linearity and background-independence for non-$y$ spectral distortions}

\begin{figure*}
   \centering
    \includegraphics[width=\textwidth]{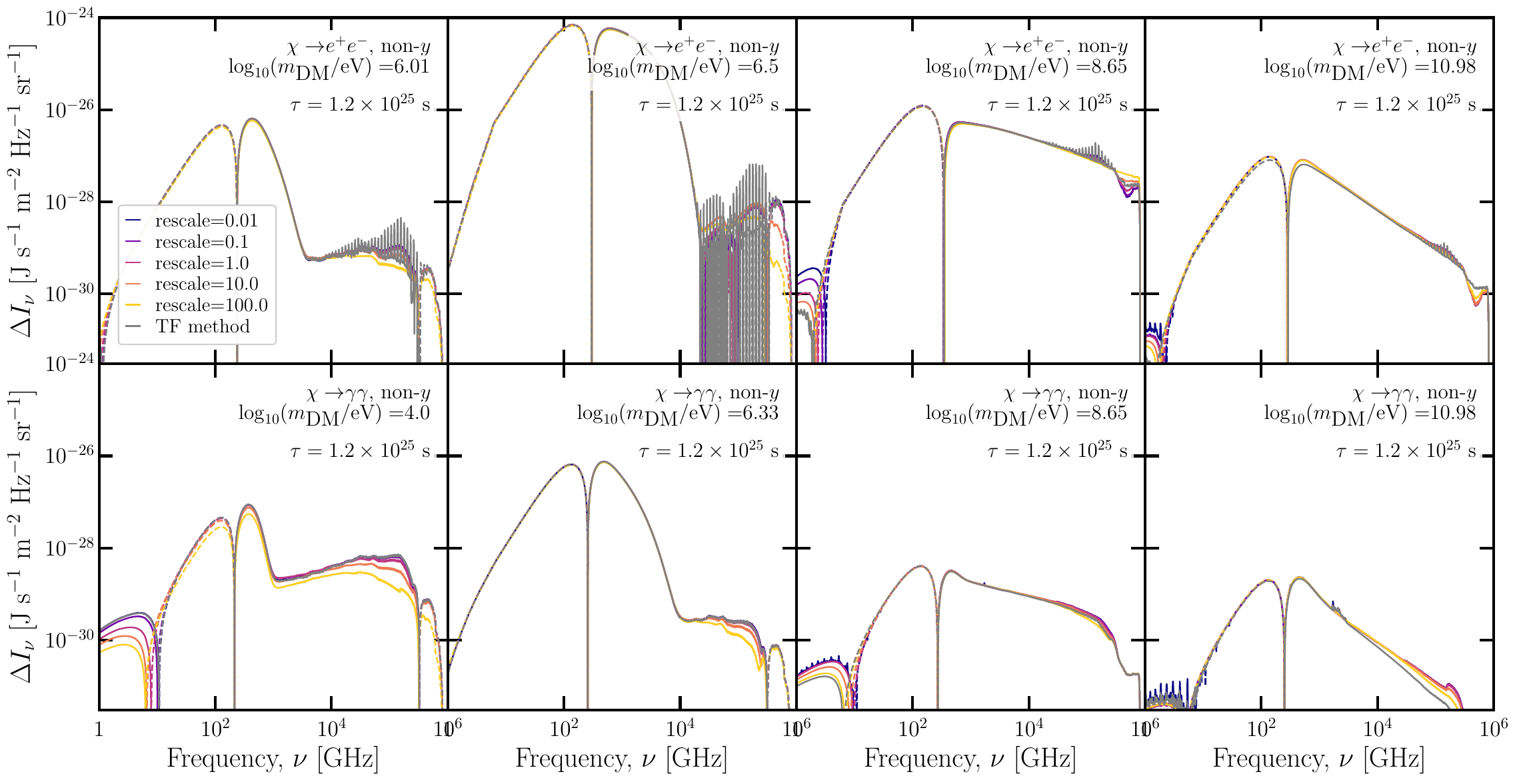}
    \caption{
    Predicted spectral distortion for DM decaying to $e^+e^-$ pairs (upper row) or photons (lower row) with an example lifetime of $\tau=1.2\times 10^{25}$ s. From left to right, the four columns correspond to injected particle kinetic energies of 5 keV, 1.06 MeV, 224 MeV, and 47.3 GeV. Colored lines show the results of computing the spectral distortion directly in \DH, for lifetimes longer or shorter than the baseline, and then rescaling the distortion accordingly; ``rescale'' in the legend indicates the factor by which the energy injection is multiplied and the resulting signal is divided (this is the inverse of the factor multiplying the lifetime, so ``rescale=0.01'' corresponds to a reduced injection / longer lifetime). Gray lines show the result of using the transfer function method (with a discrete sum rather than an integral). Dashed lines indicate a negative distortion.
    }
    \label{fig:dec_benchmark}
\end{figure*}

\begin{figure*}
   \centering
    \includegraphics[width=\textwidth]{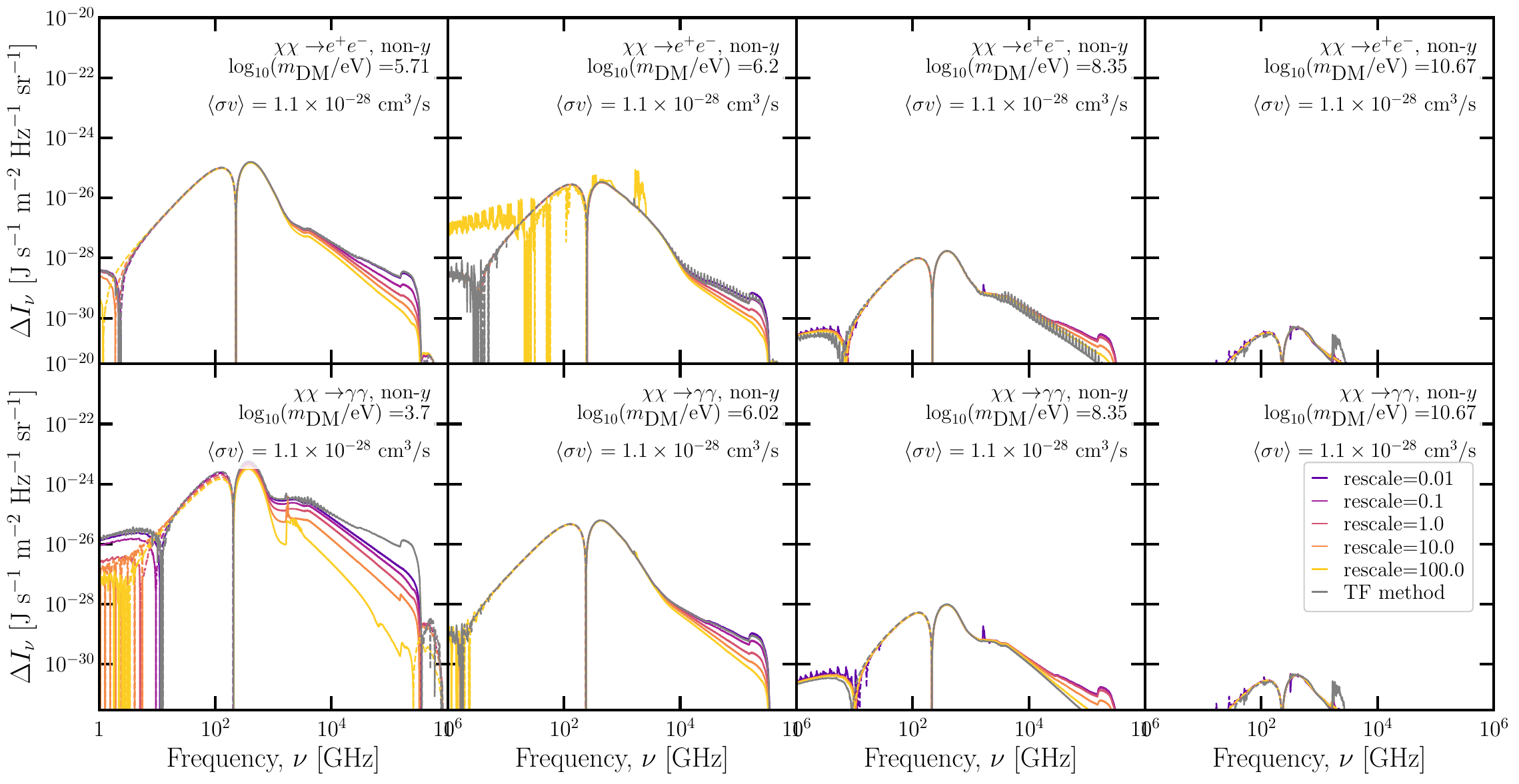}
    \caption{
    Predicted spectral distortion for DM annihilating to $e^+e^-$ pairs (upper row) or photons (lower row) with an example cross section of $\langle\sigma v\rangle=1.1\times 10^{-28}$ cm$^3$/s. From left to right, the four columns correspond to injected particle kinetic energies of 5 keV, 1.06 MeV, 224 MeV, and 47.3 GeV. Colored lines show the results of computing the spectral distortion directly in \DH, for annihilation cross sections larger or smaller than the baseline, and then rescaling the distortion accordingly; ``rescale'' in the legend indicates the factor by which the energy injection is multiplied and the resulting signal is divided (this is the same as the factor multiplying the annihilation cross section, so ``rescale=0.01'' corresponds to a reduced injection / smaller cross section). Gray lines show the result of using the transfer function method (with a discrete sum rather than an integral). Dashed lines indicate a negative distortion.
    }
    \label{fig:ann_benchmark}
\end{figure*}

We show in Fig.~\ref{fig:dec_benchmark} the result of computing the non-$y$ spectral distortion from several sample decaying DM models with \DH, and alternatively with the transfer function method (which is linear by construction), computed as in App.~\ref{app:lookup_use} with the injection-redshift binning corresponding to the native spacing of the entries in the lookup table. For this example we use a baseline lifetime of $\tau=1.2\times 10^{25}$s; this is the lifetime limit based on CMB anisotropies for 450 MeV DM decaying to $e^+ e^-$, which was identified in Ref.~\cite{Liu:2023nct} as a benchmark channel with a substantial non-$y$ spectral distortion. We show the effect of rescaling this lifetime by up to two orders of magnitude in either direction, to explore the linearity of the non-$y$ spectral distortion with respect to energy injection. We then rescale the resulting spectral distortion (defined relative to the baseline Standard Model distortion with no energy injection) by the factor $\tau/\tau_\mathrm{ref}$, with $\tau_\mathrm{ref}$ the baseline lifetime, so that perfect linearity corresponds to identical spectral distortion predictions for different rescaling factors. 

We observe that in this lifetime regime, the linearity approximation is generally quite good. Numerical noise becomes an issue for very long decay lifetimes, and there can also be line-like artifacts in the transfer function method as the logarithmic spacing between redshift bins is larger than the logarithmic spacing between frequency bins, and so the transfer function method cannot resolve small-scale spectral structure. The comb-like structure could be removed by rebinning into wider frequency bins, using finer injection-redshift bins, or interpolating the transfer function and then performing an integral (or finely-binned sum) rather than simply summing over contributions for different injection redshifts. 
For the forecasts presented below and in \citetalias{paperIII}, we use the last option: each tabulated spectrum is redshifted to intermediate injection redshifts (in order to account for the redshifting of atomic line contributions) and interpolated between neighboring table redshifts before integrating, without frequency rebinning. 
There are also some non-linear effects at very high frequencies which we expect are not spurious. However, the agreement is generally good and free of artifacts in the transfer function method for frequencies below $10^4$ GHz, which are of the greatest interest for proposed CMB spectroscopy experiments. Fig.~\ref{fig:ann_benchmark} shows the analogous results for annihilation with a baseline cross section of $\sigma v = 1.1\times 10^{-28}$ cm$^3$/s (corresponding to the CMB anisotropy limit for injection at the same energy as our decay benchmark \cite{Liu:2023nct}), with similar qualitative behavior. Appendix~\ref{app:linearity-tests} shows further tests of the linearity and stability of the transfer function results.

\subsection{Extension to lower redshifts}
\label{sec:low_z_tables}

\begin{figure*}
    \centering
    \includegraphics[width=0.9\linewidth]{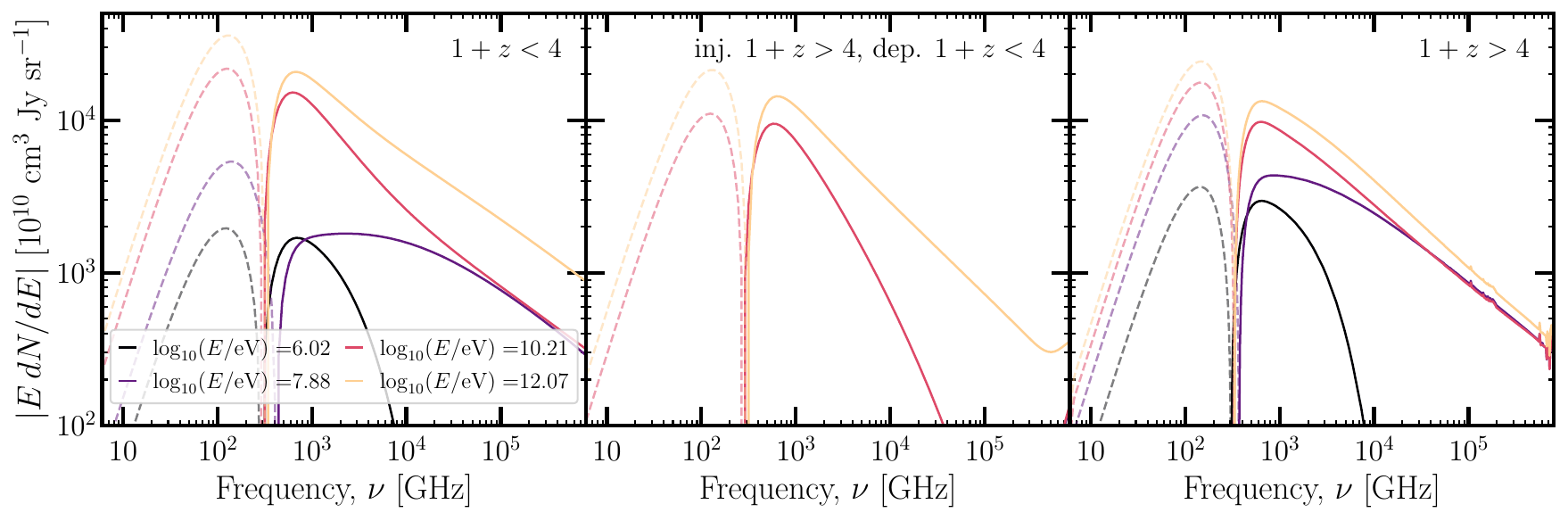}
    \caption{
        Comparison of the lookup tables used to generate spectral distortions from $e^+e^-$ injections (excluding contributions from heating, e.g. $y$-type distortions).
        In the legend, $E$ here denotes the kinetic energy of the individual leptons.
        The left panel shows examples from the transfer function for low-redshift injection and deposition, the middle panel is for high-redshift injection and low-redshift deposition, and the right panel is high -redshift injection and deposition (i.e. \DH outputs).
        In all cases, the redshift of injection is approximately $1+z_\mathrm{inj} = 4.5$ (although the low redshift method is used only for $1+z_\mathrm{inj} < 4$ in the full pipeline, we provide injection redshifts up to $1+z_\mathrm{inj} = 5$ for validation).
        Here, we use the native units of the lookup tables, which were chosen so that the stored values were of reasonable magnitude.
    }
    \label{fig:lookup_nony}
\end{figure*}
\begin{figure}
    \centering
    \includegraphics[width=0.9\linewidth]{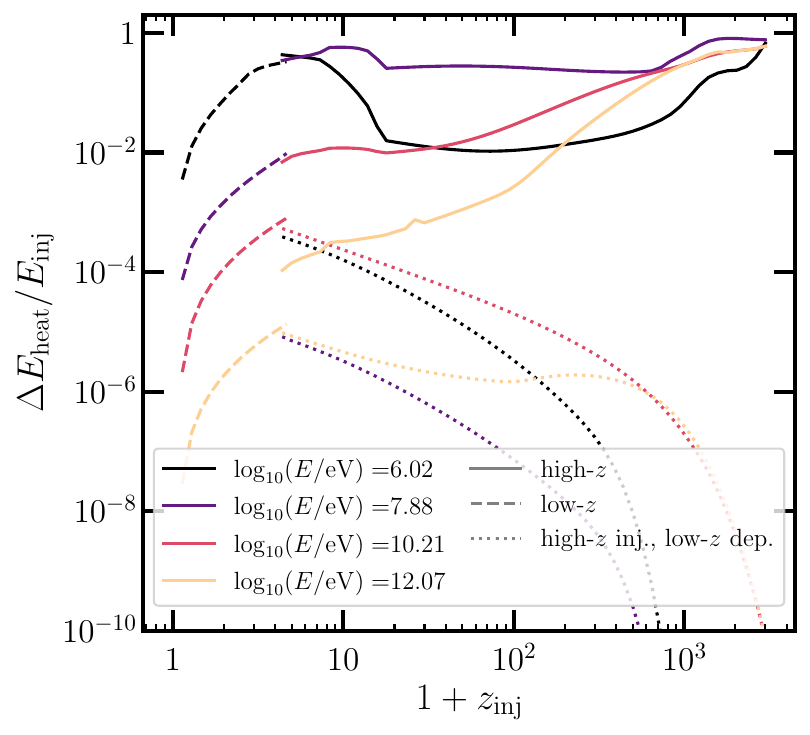}
    \caption{
        Comparison of the lookup tables for contributions to heating from $e^+e^-$ injections, which are used for both the global matter temperature evolution and generating $y$-type spectral distortions.
        In the legend, $E$ here denotes the kinetic energy of the individual leptons.
        For each value of $1+z_\mathrm{inj}$, the tables are integrated along $1+z_\mathrm{dep}$ to obtain the fraction of the injected energy that was deposited in the form of heat.
        Solid lines are the \DH outputs; dashed lines are the outputs of the low-$z$ method described in \citetalias{paperI}.
        There is a discontinuity between the two, associated with (1) double ionization of the remaining singly-ionized helium and (2) \DH assumes electrons deposit their energy quickly and resolves their energy deposition instantaneously, while this assumption is dropped in the low-redshift calculation.
        Dotted lines show the heat deposited at $1+z_\mathrm{dep}<4$ by the photons left over from injections at $1+z_\mathrm{inj}\geq4$ (the third set of tables described in the text).
    }
    \label{fig:lookup_heat}
\end{figure}
As described in \citetalias{paperI}, we have developed a new method for calculating the contributions to the spectral distortion and heating from $1+z < 4$, when the universe is fully ionized and electrons are cooling slowly enough that some of the assumptions baked into \DH break down.
The methods described above for generating lookup tables can be straightforwardly generalized to obtain the lookup tables for energy injections after $1+z = 4$.

In addition, while \DH resolves the cooling cascade of an electron at the same time step in which it was created, the same is not true for photons.
Hence, all electrons injected before $1+z = 4$ deposit their energy before $1+z = 4$, but photons leftover in \DH at $1+z = 4$ may deposit their energy at later redshifts, and this deposition is not captured by \DH.
Hence, we must build a third set of lookup tables for injections at $1+z \geq 4$ and depositions at $1+z < 4$, by taking the photons output by \DH for a particular injection at the end of the evolution and feeding this to the post-reionization/low-redshift method developed in \citetalias{paperI} as an initial condition for the photon spectrum.

Fig.~\ref{fig:lookup_nony} compares the spectral distortion lookup tables for $e^+ e^-$ injections across all three regimes: low-redshift injection/deposition, high-redshift injection and low-redshift deposition, and high-redshift injection/deposition.
For the spectral distortions, the contributions across all three are comparable when injecting electrons at relatively high energies, $E \gtrsim 10$~GeV.
At lower energies, the contributions from high redshift injection/low redshift deposition are negligible, but of significant amplitude in the other two regimes.

Fig.~\ref{fig:lookup_heat} similarly shows the results from the heating lookup table for $e^+ e^-$ injections across all three regimes.
For a given value of $z_\mathrm{inj}$, we integrate the lookup table over all deposition redshifts in order to obtain the fraction of energy that is ultimately deposited into heat, $\Delta E_\mathrm{heat} / E_\mathrm{inj}$.
For $1+z_\mathrm{inj} > 4$, we see that the late-redshift deposition (dotted) is subdominant to high-redshift deposition (solid) for all injection redshifts.
The dashed lines show the results for injection and deposition at $1+z < 4$. The behavior across the transition is quite different for different initial electron energies; we can understand this behavior as follows.

Following the similar discussion in \citetalias{paperI}, we note that for injections of pairs with individual kinetic energies of $E_\mathrm{kin} \sim 1$~MeV, the solid and dashed curves match almost perfectly, and the dotted curve is small compared to the other two (subpercent). This is because the cooling cascade is simple and largely prompt: electrons cool through inverse Compton scattering and heating, depositing a significant fraction of their energy into heat,\footnote{In \citetalias{paperI} we found that at $1+z=4$ the crossover between these processes occurs for an injection energy around 1 MeV, with heating dominating at lower energies and inverse Compton scattering at higher energies.} and thermalize with the background; positrons annihilate into photons, liberating their mass energy, but these photons are nearly free-streaming at the redshift in question and so the subsequent deposition from this channel (captured in the dotted line for $1 + z_\text{inj} > 4$) is small. While the low-redshift treatment accounts for the fact that the electrons do not cool instantaneously, in contrast to the high-redshift treatment which assumes electrons lose all of their available energy in a single time step, the impact on the total amount of heat that is eventually deposited appears to be modest.

The discontinuities at higher energies arise because photoionization is critical to efficient heating by higher-energy electrons, and the two methods correspond to different ionization states for the intergalactic medium. \DH still contains helium that is not yet fully ionized at $1+z\approx4$, together with traces of neutral hydrogen, since its tables extend only down to $x_\mathrm{HI} \sim 4.5 \times 10^{-5}$, whereas the low-redshift method of \citetalias{paperI} assumes a fully ionized plasma. We do not attempt to fully model double helium reionization (which is thought to take place around $z\sim 3$ (e.g.~\cite{Worseck:2018gyg}) but instead use this simple step-function approximation.

In \DH, the photons up-scattered by the cooling electrons can photoionize helium and the residual hydrogen, and the resulting photoelectrons heat the gas very efficiently. In the absence of photoionization, an electron injected with $E_\mathrm{inj}\gg$~MeV loses most of its energy by inverse Compton scattering and heats the gas directly only once it has cooled below $E_\mathrm{kin} \sim 1$~MeV, where Coulomb losses take over; the fraction of the electron's initial energy deposited into heating can thus be estimated as $\sim10^6~\mathrm{eV}/E_\mathrm{inj}$ (and for electrons injected with $\sim$ MeV kinetic energy, we expect this ratio to be $\mathcal{O}(1)$, as we have already discussed). When photoionization is allowed, however, the photons produced by inverse Compton scattering can photoionize the gas efficiently if their energy is roughly in the range $13.6~\mathrm{eV}\lesssim E_\gamma\lesssim1$~keV. At $1+z=4$, this corresponds to boosting the energy of the CMB photons by 4-6 orders of magnitude, meaning the electron should have an energy of order $2-3\times$ its mass. Thus we expect that when neutral gas is present, an electron injected in this range ($E_\mathrm{inj} \sim 5\times 10^{7-8}$ eV) will deposit a $\mathcal{O}(1)$ fraction of its energy into photons which subsequently produce secondary electrons, which can efficiently heat the gas. Electrons at even higher energies will cool via inverse Compton scattering until they enter this range and subsequently will deposit much of their kinetic energy into heating. Thus in this case, we can estimate the fraction of power deposited into heating  as $\sim5\times10^8~\mathrm{eV}/E_\mathrm{inj}$~\cite{paperI}. Of course, there can also be some heating from Compton scattering of the bath of high-energy photons resulting from the original inverse Compton scattering.

Testing this intuition against Fig.~\ref{fig:lookup_heat}, we observe that for $E_\mathrm{inj} \sim 10^8$~eV, the fraction of power deposited into heat is $\mathcal{O}(1)$ for injections at $1 +z_\text{inj} > 4$ (i.e.~injections into a medium with singly-ionized helium and traces of neutral gas; solid line), as expected, but then drops to $\mathcal{O}(10^{-2})$ for injections occurring once the universe is modeled as fully ionized (dashed line). This is consistent with our estimates above. The dotted line is very small,  because the photons produced by inverse Compton scattering from high-redshift injections are largely promptly absorbed by photoionization. 

For higher initial energies (the examples with $E_\mathrm{inj} \gtrsim 10^{10}$ eV), the solid line is at the $10^{-2}$ level at the crossover point for $E_\mathrm{inj}=10^{10.21}$ eV and at the $10^{-4}$ level for $E_\mathrm{inj}=10^{12.07}$ eV, broadly in line with our estimates (for the $1 + z>4$ universe where photionization is an available channel). The transition from the solid to the dashed line corresponds to about a one-order-of-magnitude drop, which is a smaller change than we would expect from the arguments above, suggesting that not {\it all} the heating for injections at $1 + z_\text{inj} < 4$ is coming from the remaining kinetic energy once the electrons cool down to the MeV scale. This is consistent with the fact that in both these examples, the dotted line coincides closely with the dashed line at the transition point; this suggests that both before and after $1+z_\text{inj}=4$, injection at these high energies produces a bath of photons that eventually deposits a small fraction of its energy into heating, and the relevant interactions (inverse Compton scattering followed by Compton scattering) are not very sensitive to the ionization state of the plasma.

%%%%%%%%%%%%%%%%%
\section{Results}
\label{sec:results}
%%%%%%%%%%%%%%%%%
\subsection{Validation of the fast interface}

\begin{figure*}[t]
    \centering
    \includegraphics[width=\textwidth]{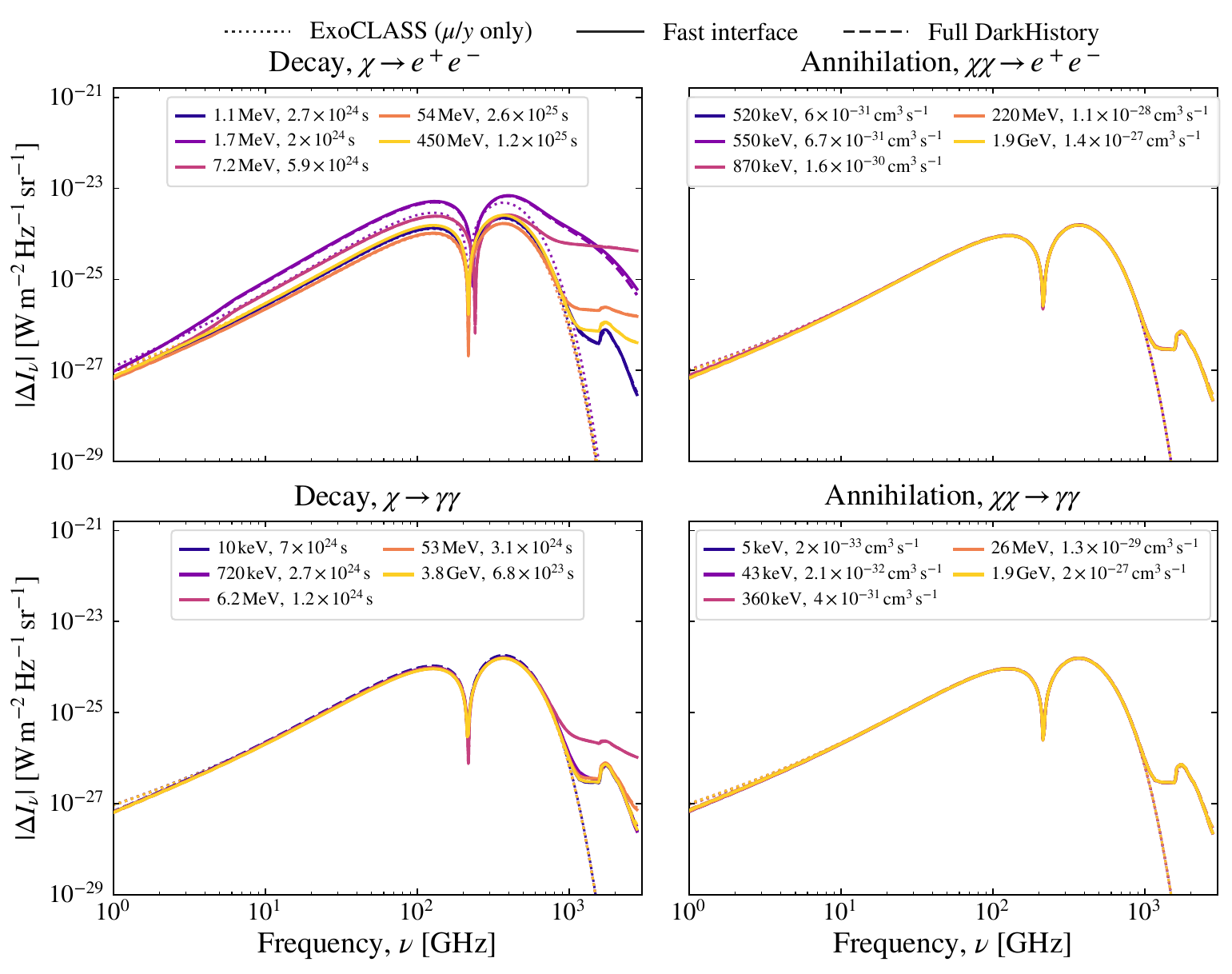}
    \caption{Validation across injection channel and dark-matter mass: $\mu$/$y$-only \ExoCLASS (dotted), the fast \DarkAges/transfer-function pipeline (solid), and the full \DH calculation (dashed), for decay (left) and annihilation (right) into $e^+e^-$ (top) and $\gamma\gamma$ (bottom).  All calculations include the Puchwein reionization history and integrate the distortion down to $1+z=4$.  Each panel shows three low-mass and two heavier benchmarks from Fig.~2 of Ref.~\cite{Liu:2023nct}; colour runs from purple to orange with increasing mass, and the in-panel legend gives the corresponding $(m_\chi,\tau_\chi)$ or $(m_\chi,\langle\sigma v\rangle)$ values explicitly.  We plot $|\Delta I_\nu|$ because linestyle identifies the pipeline.  The missing high-frequency residual in the $\mu$/$y$-only treatment is clearest in the decay panels.  The apparent overlap of the fast and full curves on this logarithmic plot is partly set by their common $\Lambda$CDM distortion; the remaining differences are discussed in the text.
	}
    \label{fig:scan_validation}
\end{figure*}

\begin{figure*}[t]\
    \centering
    \includegraphics[width=\textwidth]{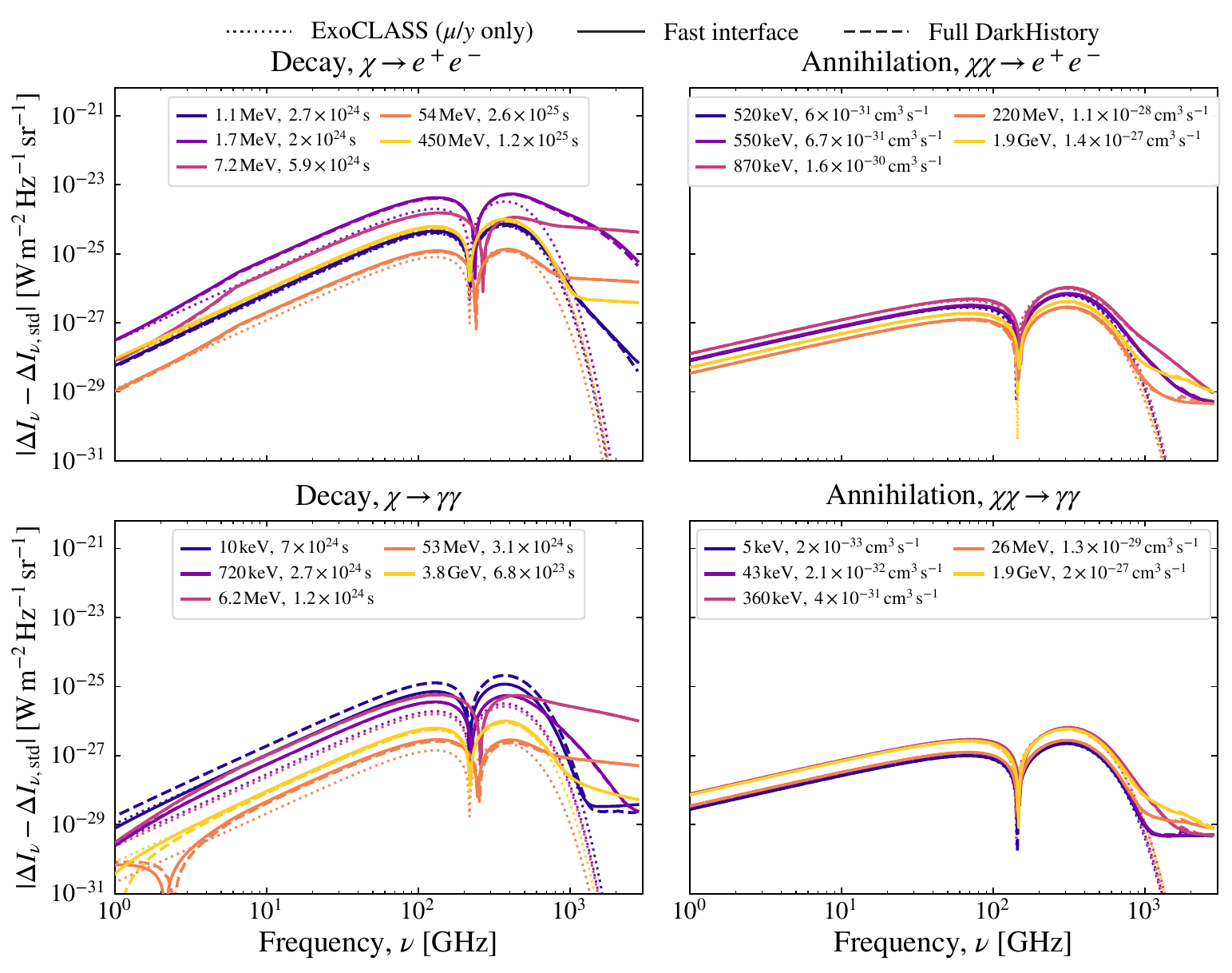}
    \caption{Same as Fig.~\ref{fig:scan_validation}, with the $\Lambda$CDM signal (including contributions from the Puchwein reionization model) subtracted.}
    \label{fig:scan_validation_subtracted}
\end{figure*}

\begin{figure*}[t]
    \centering
    \includegraphics[width=\textwidth]{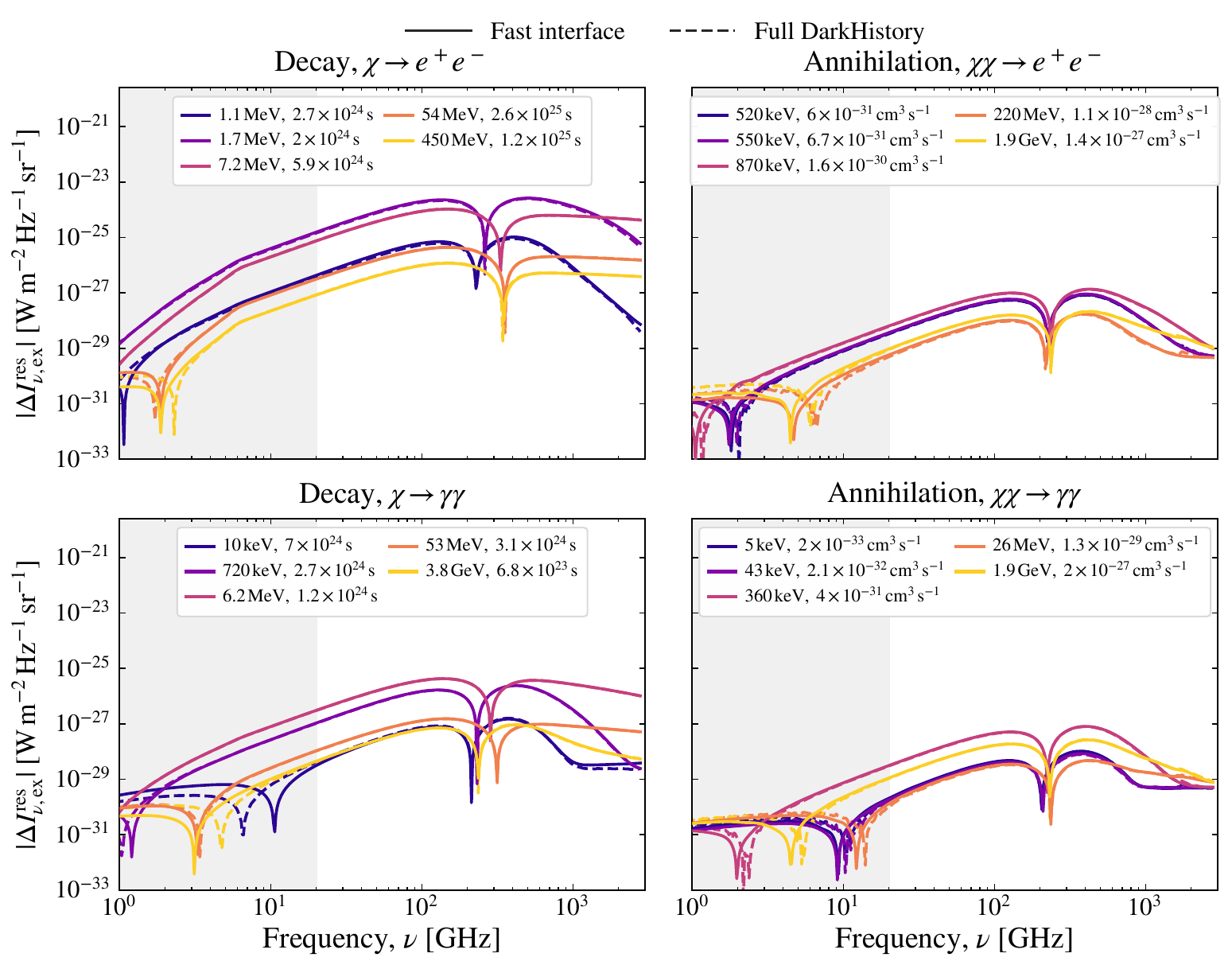}
    \caption{Exotic non-$y$ residual for the same benchmarks and colours as Figs.~\ref{fig:scan_validation} and \ref{fig:scan_validation_subtracted}.  Solid curves show the fast interface and dashed curves the full interface with $n_\mathrm{max}=200$.  The residual excludes the temperature-shift, $\mu$, and $y$ components as computed by each code; we subtract the residual of a negligible-injection run from the same pipeline before taking the magnitude, $|\Delta I_\nu^{\rm res}-\Delta I_{\nu,\rm std}^{\rm res}|$, so that the plot shows only the contribution of the exotic injection.  The $\mu$/$y$-only treatment has no such residual and is omitted.  Grey shading below $20$~GHz marks frequencies outside the most robust linearity tests, where cancellations and fine structure require caution.}
    \label{fig:scan_validation_residual}
\end{figure*}

\begin{figure*}[t]
    \centering
    \includegraphics[width=0.8\textwidth]{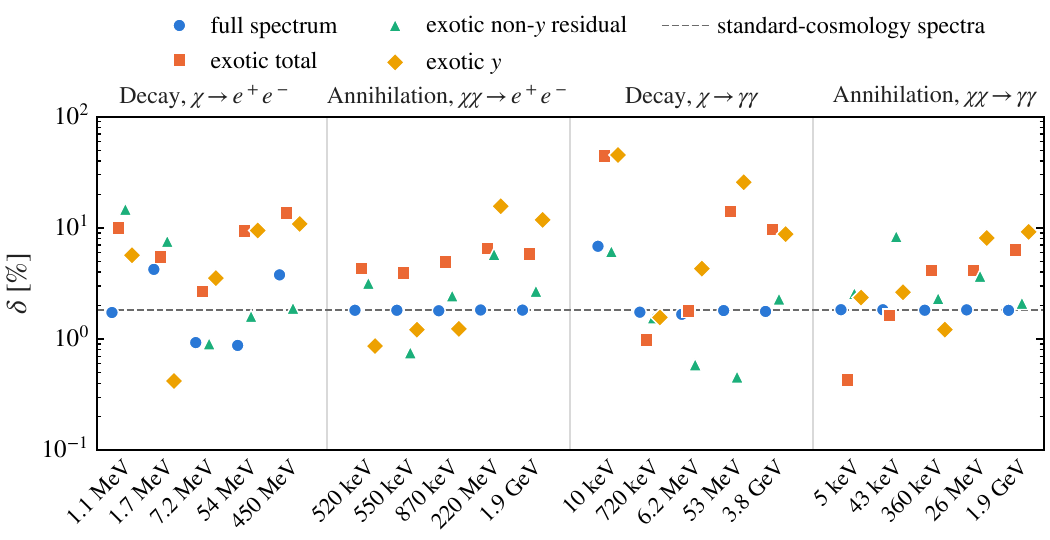}
    \caption{
    Relative difference $\delta\equiv\|\Delta I_\mathrm{fast}-\Delta I_\mathrm{full}\|_2/\|\Delta I_\mathrm{full}\|_2$ between the fast and full interfaces, on a uniform 15-GHz grid from 20 to 2495~GHz, for the 20 benchmarks of Figs.~\ref{fig:scan_validation}--\ref{fig:scan_validation_residual}.  We show $\delta$ for the full spectrum, the exotic total, the exotic non-$y$ residual, and the exotic $y$ component; exotic quantities are obtained by subtracting each pipeline's own no-injection spectrum.  The dashed line shows $\delta$ between the two pipelines' no-injection spectra, a $y$-type offset from slightly different temperature histories after reionization; the full-spectrum $\delta$ approaches it when the exotic signal is small, without being a strict lower bound as compensation can occur.
     }
    \label{fig:epsilon_summary}
\end{figure*}

Figure~\ref{fig:scan_validation} validates the fast pipeline of Sec.~\ref{sec:fast} against both the $\mu$/$y$-only \ExoCLASS treatment (no residual distortion) and the full \DH calculation of Sec.~\ref{sec:full}, here run with $n_\mathrm{max}=200$.
We consider decay and annihilation into either $e^+e^-$ or $\gamma\gamma$ over the full mass range, pairing each mass with the corresponding $\tau$ or $\langle\sigma v\rangle$ benchmark of Ref.~\cite{Liu:2023nct}, chosen to be at the limit from CMB anisotropies.  
All three calculations include the Puchwein reionization history \cite{Puchwein:2018arm}, matching the background used to generate the transfer functions. In the fast pipeline, the helium ionization history during reionization is read from a table computed with \DH for the same Puchwein model, since the recombination modules of \CLASS do not follow doubly ionized helium at late times and the stellar ionizing background only enters its hydrogen equation; the corresponding He\,\textsc{i} and He\,\textsc{ii} photoheating is included.  
Appendix~\ref{app:reionization-consistency} separately illustrates the dependence on this background choice.  
In these comparisons, the distortion is integrated down to $1+z=4$ (\texttt{sd\_z\_min}$\,=3$), without the post-reionization contribution of \citetalias{paperI}, so that both interfaces cover the same redshift range. 
Published \CLASS-based studies of exotic energy injection~\cite{Lucca:2019rxf,Fu:2020wkq} stop the distortion integration at recombination and treat the late-time $y$ distortion as a nuisance parameter; here the $\mu$/$y$-only \ExoCLASS calculation is extended to the same $1+z=4$ for comparison. 
The full-interface runs use the ``total" mode described in Sec.~\ref{sec:full} (Fig.~\ref{fig:architecture}), except for the decomposition into non-$y$ residual and $y$ (Fig.~\ref{fig:scan_validation_residual} and the non-$y$ and $y$ points of Fig.~\ref{fig:epsilon_summary}), which uses the ``residual" mode described in App.~\ref{app:tutorial}, with \texttt{iterations=1}, \texttt{rtol=1e-4}, \texttt{coarsen\_factor=16}, \texttt{high\_rs=1555}, backreaction, and the helium three-level atom (\texttt{helium\_TLA=yes}); these validation settings differ from those used to construct the transfer functions in Sec.~\ref{sec:fast} in order to speed up the cross-check calculation.  
Above \texttt{high\_rs}, \CLASS evolves the thermal history with the \DarkAges deposition efficiencies (Sec.~\ref{sec:full}).

The fast and full-\DH calculations agree well across the frequency range relevant for future spectrometers. We quantify the agreement through the relative difference $\delta\equiv\|\Delta I_\mathrm{fast}-\Delta I_\mathrm{full}\|_2/\|\Delta I_\mathrm{full}\|_2$, evaluated on a uniform 15-GHz grid from $20$ to $2495$~GHz; all percentages below refer to $\delta$.  For a measurement with uniform noise per frequency channel, the numerator is proportional to $\sqrt{\Delta\chi^2}$ between the two predictions, so $\delta$ tracks how strongly the likelihood responds to the difference, although it is not itself a forecast error. Over this frequency range, the full spectra shown in Fig.~\ref{fig:scan_validation} differ by less than $2\%$ for 17 of the 20 displayed benchmarks and by less than $5\%$ for 19 of them.  The largest difference is $\sim7\%$, for the $10$~keV photon-decay benchmark.
Even in this case, the fast calculation reproduces the broad frequency dependence well, and the discrepancy is primarily an overall amplitude shift.  The annihilation curves are nearly indistinguishable, although their exotic contribution is small compared with the common standard-cosmology distortion.

This behavior is consistent with the transfer-function tests in Figs.~\ref{fig:dec_benchmark} and \ref{fig:ann_benchmark} and with the element-by-element tests shown later in Appendix~\ref{app:linearity-tests} in Figs.~\ref{fig:linearity_nony_phot} and \ref{fig:linearity_nony_elec}.  Those tests show that the non-$y$ transfer functions are generally stable and accurately reproduce the full calculation below $10^4$~GHz, while the clearest discrepancies occur for low-energy photon injection around recombination and in small-scale structure at very high frequency.  The somewhat poorer agreement for the $10$~keV photon-decay case is therefore expected.  

Figure~\ref{fig:scan_validation_subtracted} quantifies the difference solely in the exotic contributions.  After subtracting each pipeline's own standard-cosmology spectrum, the total exotic signal agrees within $\sim10\%$ for 17 benchmarks, but differs by $\sim15\%$ for the $450$~MeV electron-pair and $53$~MeV photon-decay benchmarks and by $\sim45\%$ for the $10$~keV photon-decay benchmark, whereas the non-$y$ residual alone (shown in Fig.~\ref{fig:scan_validation_residual}) differs by only $\lesssim1\%$ and $\sim6\%$ in the two photon-decay cases.  Over all 20 benchmarks the exotic non-$y$ residual agrees within $4\%$ in 15 cases and within $15\%$ in all cases (the largest difference is for $1.1$~MeV electron-pair decay).  The remaining offsets are therefore dominated by the thermal $y$ contribution; for the annihilation benchmarks, by contrast, the exotic $y$ component agrees within $\sim3\%$ for the six benchmarks below $1$~MeV and within $\sim15\%$ for the four heavier ones, and the total exotic signal within $\sim7\%$.  Since in the ``residual" mode runs used for this decomposition both interfaces compute this contribution with \CLASS from their respective temperature and ionization histories, these differences reflect nonlinearities in the evolved thermal histories rather than the $y$ calculation itself.  The transfer functions are linear by construction, whereas the full interface includes backreaction and the helium three-level atom; significant nonlinear effects in the temperature history were already found in Ref.~\cite{Liu:2019bbm}.  Figure~\ref{fig:epsilon_summary} summarizes $\delta$ for all benchmarks; for 15 of them, the full-spectrum value is close to the $\sim2\%$ difference between the two pipelines' no-injection spectra, an almost pure $y$-type offset induced by slightly different temperature histories after reionization from the Puchwein model. Since the exotic signal can partly offset this difference, it is not a strict lower bound and some injection scenarios reach a slightly better agreement.

The exotic non-$y$ residual of the annihilation benchmarks changes sign below $\sim10$~GHz, producing the sharp dips in Fig.~\ref{fig:scan_validation_residual}.  There are some differences in the frequency where this sign change occurs: for $1.9$~GeV annihilation into $e^+e^-$, it occurs near $4.5$~GHz in the fast calculation and near $6$~GHz in the full calculation.  These frequencies lie outside the range of approximately $20$--$10^4$~GHz over which we have tested the linearity of the transfer functions.  

The contrast with the $\mu$/$y$-only \ExoCLASS calculation is much more significant.  That treatment includes only the $\mu$- and $y$-type distortions and entirely misses the residual non-$y$ signal produced by the cooling cascade.  As a result, it omits the broad inverse-Compton tail and associated high-frequency structure visible in the decay panels; for the low-mass benchmarks this missing contribution changes the predicted signal by orders of magnitude over part of the spectrum.  The residual distortion is therefore not a small refinement to the old result, but an essential component of the observable signal targeted by the new calculation.

\subsection{Mapping out the discovery potential of CMB spectral distortions}

\begin{figure*}[t]
    \centering
    \includegraphics[width=01\textwidth]{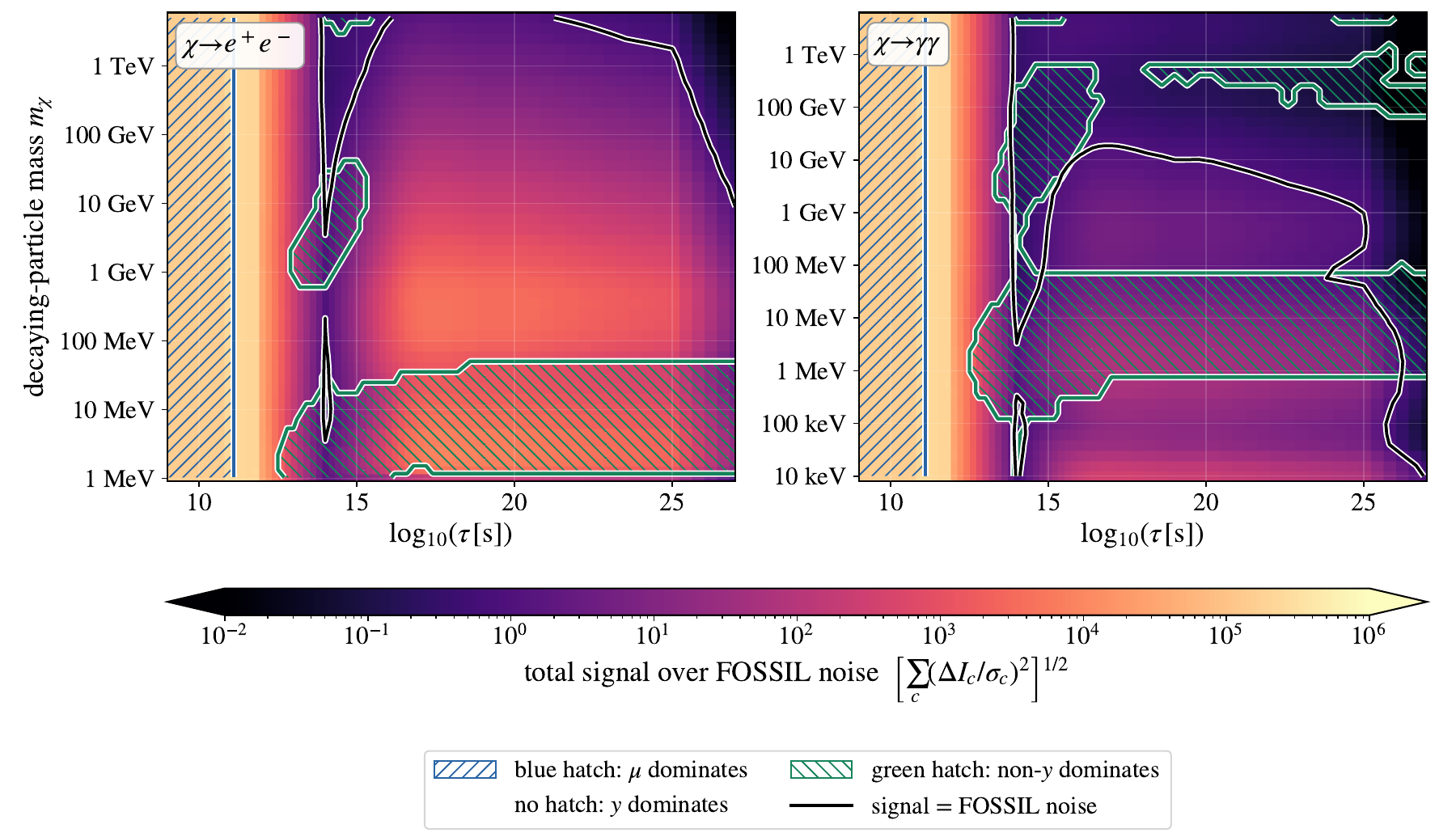}
    \caption{Integrated spectral distortion within the FOSSIL band sourced by $\chi\to e^+e^-$ (left) and $\chi\to\gamma\gamma$ (right) decay across dark-matter mass and lifetime, with the decaying fraction set by the most restrictive of the CMB-anisotropy boundary of Ref.~\cite{Poulin:2016anj} and the COBE/FIRAS limits $|\mu|\leq9\times10^{-5}$ and $|y|\leq1.5\times10^{-5}$. The color scale shows the signal-to-noise ratio of the total exotic spectrum (baseline without exotic injection subtracted) against the FOSSIL per-channel sensitivity, $[\sum_c(\Delta I_c/\sigma_c)^2]^{1/2}$, without marginalization over foregrounds or the late-time $y$ distortion. Blue hatching identifies regions dominated by $\mu$ distortions, green hatching identifies regions dominated by the residual non-$\mu$, non-$y$ component, and unhatched regions are $y$ dominated; hatched or unhatched islands of three grid cells or fewer are absorbed into the surrounding region. The black contour marks $\mathrm{SNR}=1$; darker regions lie below the noise. The calculation includes deposition at $1+z<4$.
    }
    \label{fig:fossil_dominant_regime}
\end{figure*}

Because the fast pipeline of Sec.~\ref{sec:fast} is specifically designed to capture the residual, non-$y$ piece of the spectral distortion sourced by exotic energy injection, it is useful to map out, across the dark-matter mass--lifetime plane, where this residual dominates the signal in the band of a proposed spectrometer and where the more familiar $\mu$- and $y$-type distortions dominate instead.  
We use the following configuration as a proxy for the proposed FOSSIL spectral-distortion telescope: 130 channels of width $15$~GHz between $50$ and $1985$~GHz, with the per-channel monopole sensitivity $\sigma_c$ published by the FOSSIL collaboration~\cite{FOSSIL:2026mis}, corresponding to about $1$~Jy\,sr$^{-1}$ below $300$~GHz and $0.5$--$0.9$~Jy\,sr$^{-1}$ above.

Figure~\ref{fig:fossil_dominant_regime} shows the comparison of our signals to the anticipated FOSSIL noise level for $\chi\to e^+e^-$ (left panel) and $\chi\to\gamma\gamma$ (right panel) decay on a grid of 45 masses, from the threshold $2(m_e+5~\mathrm{keV})\simeq1.03$~MeV to $5$~TeV for $e^+e^-$ and from $10$~keV, the lower edge of the photon transfer tables, to $5$~TeV for $\gamma\gamma$, and 62 lifetimes between $10^9$ and $10^{27}$~s, computed with the fast pipeline and including deposition at $1+z<4$. Unlike the full--fast comparisons of Sec.~\ref{sec:results}, which use \texttt{sharp\_sharp}, this map uses the \texttt{exact} branching-ratio prescription of Sec.~\ref{sec:class_high_z}, projected onto the 130 FOSSIL channels together with the FOSSIL per-channel noise curve $\sigma_c$ for the signal-to-noise ratio below. The \texttt{sharp\_sharp} prescription would assign all energy released between $z_{\mu y}$ and $z_{\rm th}$ to a pure $\mu$ distortion and all later energy to a pure $y$ distortion, whereas the \texttt{exact} prescription retains the intermediate spectral shapes predicted by the thermalization Green's function, which matters for the classification at $\tau\lesssim10^{12}$~s. At each point, the decaying fraction is set to the largest value allowed by both the digitized CMB-anisotropy limit of Ref.~\cite{Poulin:2016anj} and the COBE/FIRAS limits $|\mu|\leq9\times10^{-5}$ and $|y|\leq1.5\times10^{-5}$~\cite{COBE_FIRAS_Fixsen} applied to the exotic distortion. We use the same CMB boundary for both channels, since the $e^\pm$ and $\gamma$ constraints of Ref.~\cite{Poulin:2016anj} nearly coincide over injection energies of $10$~keV--$1$~TeV.  After subtracting the no-injection spectrum, we classify each point by the largest of the band-integrated magnitudes $\sum_c|\Delta I_c|\,\Delta\nu$ of the exotic $\mu$, $y$, and non-$y$ components over the 130 FOSSIL channels $c$ defined in Sec.~\ref{sec:fast} (hatching).  
The colour scale compares the total exotic spectrum $\Delta I_c$ with the per-channel sensitivity through the signal-to-noise ratio $\mathrm{SNR}=[\sum_c(\Delta I_c/\sigma_c)^2]^{1/2}$, the square root of the $\Delta\chi^2$ between the exotic and no-injection spectra for instrument noise alone; the black contour marks $\mathrm{SNR}=1$.

As is well-known from the literature~\cite{Hu:1993gc,Chluba:2011hw,Chluba:2013wsa}, decay of particles with very short lifetimes ($\tau\lesssim10^{10}$~s) leads to a signal that is $\mu$-distortion dominated: energy injected this early is kept in kinetic equilibrium with the photon bath by Compton scattering, while photon-number-changing processes are already too slow to fully restore a blackbody.  The bulk of the remaining parameter space is $y$-distortion dominated.  For $e^+e^-$, the non-$y$ residual computed by our new pipeline dominates for $m_\chi\lesssim20$~MeV at lifetimes above $\tau\simeq4\times10^{12}$~s, and in an intermediate island at $m_\chi\simeq0.7$--$50$~GeV and $\tau\simeq10^{13}$--$10^{15}$~s.  
Compared with instrument noise alone, the allowed exotic signal is large over most of the plane: the SNR reaches $\sim10^5$ in the $\mu$ era, is of order unity along $\tau\simeq10^{14}$~s, where the CMB-anisotropy limit on the decaying fraction is most restrictive, and for $e^+e^-$ falls below unity mainly there and for $m_\chi\gtrsim10$~GeV at the longest lifetimes, $\tau\gtrsim10^{21}$--$10^{27}$~s.  The SNR is up to $\sim10^4$ (median $\sim10^3$) in the low-mass residual-dominated band.  

For $\gamma\gamma$, the non-$y$ residual dominates for $m_\chi\simeq0.15$--$100$~MeV at $\tau\gtrsim3\times10^{12}$~s, with an SNR up to $\sim2\times10^3$, and in two islands at high mass, $m_\chi\simeq1$--$500$~GeV at $\tau\simeq3\times10^{13}$--$3\times10^{16}$~s and $m_\chi\simeq100$~GeV--$1$~TeV at $\tau\gtrsim10^{18}$~s, where the signal is below the noise except for $m_\chi\simeq2$--$15$~GeV in the first one.
In the $m_\chi\simeq0.15$--$100$~MeV region, the non-$y$ signal is mostly sourced by the primary photons Compton scattering, and the upscattered electrons inverse Compton scattering to then give rise to a high-frequency tail to the spectral distortion.

We remark that this is a noise-only benchmark, which assumes that the foregrounds, the CMB temperature, and the late-time astrophysical $y$ distortion are known.  Most of the allowed signal is $y$-type and therefore largely degenerate with the late-time $y$ distortion from reionization and structure formation. \citetalias{paperIII} quantifies how this degeneracy and the foregrounds reduce the reach of a FOSSIL-like spectrometer---in this work, the map corresponds to the experiment's most optimistic configuration, in which both are fixed. 
These boundaries are for building intuition, since the classification simply selects the largest of the three band-integrated components on a discrete grid.

%%%%%%%%%%%%%%%%%%%%
\clearpage
\section{Conclusion}
%%%%%%%%%%%%%%%%%%%%

We have developed and demonstrated a pipeline for computation of CMB spectral distortions sourced by exotic energy injection across all redshifts. We use \CLASS for the high-redshift (pre-recombination) distortion and evolution of the thermal history and anisotropies, and \DH to compute the exotic contributions to heating, ionization, and spectral distortions beyond Compton-$y$ distortions. 
With regards to the spectral distortion, we focus on the global signal, although spatial variations in the spectral distortion would be an interesting direction for future study.

Within this pipeline, the high-redshift temperature-shift and $\mu$ contributions follow the standard \CLASS Green's-function approach, while the thermal $y$ signal is computed directly from the evolving matter temperature and free-electron fraction through the \texttt{exact\_y} option, rather than by identifying deposited heat with photon heating.  Extending this integral to low redshift and combining it with the post-reionization propagation of \citetalias{paperI} yields a prediction of the exotic distortion that covers the full redshift range relevant to the observable signal.

We have presented both a ``full'' interface that involves running \DH directly to generate the post-recombination distortion, and takes into account the possibility that earlier energy injections modify the particle-production cascade arising from subsequent injections, and a ``fast'' interface that builds the exotic energy injection signals from linear combinations of pre-computed quantities. The latter is suitable for evaluation inside Markov chain Monte Carlo codes. It runs in about two seconds, approximately twice a standard \CLASS run and $1.3$ times a standard \ExoCLASS run, compared with about one hour for the full interface (App.~\ref{app:computational_cost}).  We have demonstrated that the linear approximation is accurate around the peak of the spectral distortion for the energy-injection rates of greatest interest: over $20$--$2495$~GHz, the full spectra of the two interfaces agree within $2\%$ for most benchmarks (chosen to be at the CMB anisotropy limit) and within $\sim7\%$ in all cases, and the cascade-induced non-$y$ residual agrees within $4\%$ for most benchmarks and within $15\%$ for all of them.  The largest remaining differences arise in the thermal $y$ contribution computed from the separately evolved ionization and temperature histories, most visibly for photon decay at $10$~keV and $53$~MeV, and, to a lesser extent, for the heavier electron-decay and annihilation benchmarks; this is likely a consequence of the non-linearity of backreaction not captured by our transfer-function approximation. We have made these tools publicly available for community use in forecasting spectral distortion signatures from energy injection,
and present instructions in Appendix~\ref{app:tutorial} for how to use both the full and fast interfaces.

Previous \CLASS-based treatments stop the distortion calculation at recombination and absorb any later $y$-type signal into the astrophysical $y$ distortion from reionization and structure formation~\cite{Lucca:2019rxf,Fu:2020wkq}. For dark-matter decay with $\tau\gtrsim10^{12}$~s, however, most of the exotic signal is produced after recombination (only for $\tau\lesssim 10^{10}$~s does the $\mu$ distortion from early energy release dominate, Fig.~\ref{fig:fossil_dominant_regime}).
The $y$-type part from exotic signals is indeed degenerate with the astrophysical $y$, but the cascade-induced residual has a distinctive spectral shape: for DM decay to $e^+e^-$, the integrated absolute residual $\sum_\nu |\Delta I_\nu| \delta \nu$ from non-$y$ distortions exceeds the $y$-distortion amplitude for DM masses below $\sim 20$ MeV. 
For decay to $\gamma\gamma$, the residual dominates for $m_\chi\simeq0.15$--$40$~MeV at $\tau\gtrsim3\times10^{12}$~s.
Against instrument noise alone, the allowed signal would be detectable by a FOSSIL-like spectrometer over most of the mass--lifetime plane for $e^+e^-$ and over a large part of it for $\gamma\gamma$ (Fig.~\ref{fig:fossil_dominant_regime}). 
We will explore the detectability of these signals in future proposed experiments in the next paper in the series, including the loss of sensitivity from foregrounds and from the degeneracy with the late-time $y$ distortion.

%%%%%%%%%%%%%%%%%%%%%%%%%%%
\section*{Acknowledgements}
%%%%%%%%%%%%%%%%%%%%%%%%%%%

We thank Julien Lavalle for his collaboration in the early stages of this work.
We also thank Bryce Cyr and Junwu Huang for useful discussions pertaining to this work. This research was supported by the MIT International Science and Technology Initiatives (MISTI) Global Seed Funds [MIT-France Fund].
W.Q. is supported by the Simons Society of Fellows through Grant No. \mbox{SFI-MPS-SFJ-00006250}.
V.P. is supported by funding from the European Research Council (ERC) under the European Union's HORIZON-ERC-2022 (grant agreement no.~101076865).  
V.P.\ acknowledges the European Union's Horizon Europe research and innovation programme under the Marie Sk\l odowska-Curie Staff Exchange grant agreement no.~101086085 -- ASYMMETRY.
TRS' work is supported by the Simons Foundation (Grant Number 929255, T.R.S) and by the U.S. Department of Energy, Office of Science, Office of High Energy Physics of U.S. Department of Energy under grant contract Number DE-SC0012567. This research was  performed in part at the Aspen Center for Physics, which is supported by National Science Foundation grant PHY-2210452; TRS thanks the Center for their hospitality. 
During the initial stages of this work, TRS was supported in part by a Guggenheim Fellowship; the Edward, Frances, and Shirley B.~Daniels Fellowship of the Harvard Radcliffe Institute; and the Bershadsky Distinguished Fellowship of the Harvard Physics Department.
The authors acknowledge the use of Anthropic's Claude AI as a research-assistance tool for code development, plotting, data analysis, and text editing.  
The scientific ideas, analysis choices and interpretation of the results are those of the authors.

%%%%%%%%%%%%%%%%%%%%%%%%%%%%%%%%%%%%%%%%%%%%%%%%%%%%%%%%%%%%%%%%%
%%%%%%%%%%%%%%%%%%%%%%%%%%%%%%%%%%%%%%%%%%%%%%%%%%%%%%%%%%%%%%%%%
\clearpage
\appendix
\begin{widetext}
%%%%%%%%%%%%%%%%%%%%%%%%%%%%%%%%%%%%%%%%%%%%%%%%%%%%%%%%%%%%%%%%%
%%%%%%%%%%%%%%%%%%%%%%%%%%%%%%%%%%%%%%%%%%%%%%%%%%%%%%%%%%%%%%%%%

\section{Computational cost}
\label{app:computational_cost}
%%%%%%%%%%%%%%%%%%%%%%%%%%%%%%%%%%%%%%%%%%%%%%%%%%%%%%%%

We compare the computational cost of the fast and full interfaces for $\chi\to e^+e^-$ and $\chi\to\gamma\gamma$. Both calculations include the thermal and non-$y$ distortions and use the same cosmology, requested CMB and distortion spectra, and redshift coverage as the validation tests in Sec.~\ref{sec:results}. Each run is normalized to a $\Lambda$CDM calculation with the same cosmology and no exotic injection, performed in the same conditions.

All benchmarks use four numerical threads on an Apple M5 Max. For each channel, three representative masses are evaluated three times; Table~\ref{tab:interface_runtime} gives the median wall time and its scatter, together with the time relative to the $\Lambda$CDM reference. The full interface recomputes the cooling cascade at each evaluation and takes about one hour. The fast interface takes less than two seconds, about twice a standard \CLASS run, independently of the channel. Of this overhead, the injection itself (energy deposition, modified thermal history, and $\mu$/$y$ distortions, i.e.\ what \texttt{ExoCLASS} computes) accounts for a factor $\sim1.6$; adding the non-$y$ residual costs a further $\sim30\%$ of a $\Lambda$CDM run. This extra cost comes almost entirely from launching a second \DarkAges process; the energy integral over the transfer functions itself takes a few tens of milliseconds. The fast interface is therefore well suited to MCMC analyses.
\begin{table}[H]
\centering
\begin{tabular}{lc@{\qquad}c}
\hline\hline
Calculation & Wall time [s] & $t/t_{\Lambda\mathrm{CDM}}$ \\
\hline
$\Lambda$CDM (no injection) & $0.8\pm0.1$ & $1$ \\
Fast, $e^+e^-$ & $1.7\pm0.1$ & $2.1\pm0.2$ \\
Full, $e^+e^-$ & $3920\pm480$ & $3150\pm270$ \\
Fast, $\gamma\gamma$ & $1.7\pm0.1$ & $2.1\pm0.1$ \\
Full, $\gamma\gamma$ & $3520\pm650$ & $3060\pm620$ \\
\hline\hline
\end{tabular}
\caption{Computational cost on four threads: median wall times and sample standard deviations from nine repeated evaluations per injected row. The electron-pair benchmarks have masses $1.7$, $54$, and $450$ MeV, and the photon-pair benchmarks $0.72$, $6.2$, and $53$ MeV, with their matched lifetimes from Sec.~\ref{sec:results}. Each normalized time is formed with the corresponding no-injection reference before taking its median and scatter; it is not the ratio of the displayed median times.}
\label{tab:interface_runtime}
\end{table}

%%%%%%%%%%%%%%%%%%%%%%%%%%%%%%%%%%%%%%%%%%%%%%%%%%%%%%%%
\section{Construction of the transfer-function tables}
\label{app:tf_construction}

In this section, we discuss in detail how to construct the transfer function tables used for the fast interface.
Each column of the tables corresponds to one \DH run with a monochromatic injection, $\frac{d\bar{N}_\ell}{dE}\propto\delta(E-E_j)$, confined to a single coarsened redshift step at $z'_k$, which collapses the integrals of Eqs.~\eqref{eq:master_fc} and \eqref{eq:master_sd}: the deposition fractions of the run give $T_c^{(\ell)}(z'_k,z,E_j)$ for all $z<z'_k$, and its present-day distortion per injection event gives $T^{(\ell)}(E_0,z'_k,E_j)$.

In order to construct the lookup table, we use the option to pass \DH arbitrary functions \texttt{rate\_func\_N} and \texttt{rate\_func\_eng}; the former governs the particle injection as a function of redshift, and the latter provides a normalization factor for power deposited into various channels during a given redshift step. For the lookup table we want to study the case where we inject power only on a single redshift step, corresponding to redshift value $1+z$ given by \texttt{start\_rs}, so we define the relevant functions as follows:

\begin{center}
\begin{minipage}{0.75\linewidth}
\begin{lstlisting}[style=python]
import darkhistory.physics as phys

def rate_func_N(rs):
    if rs<start_rs*0.9999 or rs>start_rs*1.0001:
        return 0
    else:
        return epsilon*(phys.nB*pow(rs,3)/(dlnzval*cf/phys.hubble(rs)))

def rate_func_eng(rs):
    return epsilon*(phys.nB*pow(rs,3)/(dlnzval*cf/phys.hubble(rs)))*(2*mDM)
\end{lstlisting}
\end{minipage}
\end{center}

Here \texttt{dlnz} signifies the $d\ln(1+z)$ timestep in logarithmic redshift in \DH; we set it to \texttt{dlnz=1e-3}. \texttt{cf} denotes the \DH ``coarsening factor'' that increases the timestep for most purposes (the smaller subdivided timestep is still used for computing the secondary particle-production cascade); we set it to \texttt{cf=16}. 
We scan over a set of 52 log-spaced values of \texttt{start\_rs}, with the highest value being 3000, and a log spacing of 0.128. We note that the log spacing is chosen to be an integer multiple of \texttt{dlnz}$\times$\texttt{cf}, which ensures that each choice of \texttt{start\_rs} corresponds exactly to one of the internal timesteps in \DH when the run is started from $1+z=3000$. This means the various runs have matching timesteps in the redshift range where they overlap, facilitating comparison between runs. 
This choice also facilitates initializing the temperature and ionization for runs starting at lower \texttt{start\_rs}, using the output of previous runs (with no energy injection) started at $1+z=3000$, as we will discuss below.

\texttt{mDM} here represents the total energy (mass+kinetic) of one of the two injected particles; the name corresponds to the case of dark matter annihilation, where \texttt{mDM} would denote the mass of the annihilating non-relativistic dark matter particle. \texttt{epsilon} is a parameter governing the total injected particles: specifically, \texttt{rate\_func\_N} describes the number of injection events per volume per time, and so \texttt{epsilon} denotes the number of injection events per baryon over the course of the (coarsened) timestep.

The choice of the \texttt{epsilon} normalization parameter is somewhat arbitrary. If it is chosen too large, the spectral distortion will be non-linear and will depend on the specific value of \texttt{epsilon}. If it is too small, numerical errors may dominate the extraction of the spectral distortion. We found that numerical stability was achieved for \texttt{epsilon} $\gtrsim 10^{-8}$, and chose to compute the injections by default for \texttt{epsilon} $=10^{-7}$, checking linearity with \texttt{epsilon} $=10^{-8}$ for a limited number of injection redshifts. We also perform runs with a very small \texttt{epsilon} ($10^{-20}$) for each starting redshift, to obtain the baseline distortion with no energy injection; this result is subtracted to obtain the distortion sourced by energy injection.\footnote{We also tested the effect of using a single baseline run initialized at $1+z=3000$, and taking the baseline distortion to be the contributions from redshifts below \texttt{start\_rs} in this run. This approach would reduce the computational cost of the baseline runs, but introduces a difference between the baseline and energy-injection runs corresponding to the initial condition on the spectral distortion at $\texttt{start\_rs}$; we found this led to noticeable errors in some cases, especially for  \texttt{start\_rs} around the recombination epoch. Since in any case the computational cost of the baseline runs (one per redshift) is small compared to those of the energy-injection runs (one per redshift, species of injection, and energy of injection), we decided to compute separate baselines for each \texttt{start\_rs}.}

We did find one example where linearity broke down between $\epsilon=10^{-7}$ and $10^{-8}$, for the very highest mass bin we tested, corresponding to an injection energy of 3.4 TeV. We found that linearity was restored between $\epsilon=10^{-8}$ and $10^{-9}$, so for this mass value only, we instead computed the lookup table entries using $\epsilon=10^{-9}$ rather than $\epsilon=10^{-7}$. We note that because $\epsilon$ parameterizes the number of injection events per baryon rather than the amount of energy injected per baryon, higher energies of injection (or DM masses in the annihilation/decay cases) will lead to more overall energy injection for fixed $\epsilon$. Thus it is not unexpected that the breakdown of linearity occurs first (i.e.~at the smallest values of $\epsilon$) for the largest masses we consider.

We also need the injected particle spectrum. We construct our lookup table from injections of $e^+e^-$ pairs and pairs of photons, with 20 log-spaced kinetic energies ranging from 5 keV to 3.43 TeV. The injection spectrum is specified in \DH by the functions \texttt{in\_spec\_elec} and \texttt{in\_spec\_phot}, and they can be initialized as follows, where \texttt{pri} stands for ``primary'' and can be set to ``elec'' or ``phot'' as appropriate for $e^+e^-$ or photon injections. Note that the \texttt{decay=False} command is set even if we intend to use these transfer functions to study decaying dark matter; this choice means only that the \texttt{mDM} argument is interpreted as the energy of each injected particle in a pair (consistent with the discussion above), not the total energy of injection.

\begin{center}
\begin{minipage}{0.75\linewidth}
\begin{lstlisting}[style=python]
import darkhistory.spec.pppc as pppc

in_spec_elec=pppc.get_pppc_spec(mDM,eleceng,pri+'_delta','elec',decay=False)

in_spec_phot=pppc.get_pppc_spec(mDM,photeng,pri+'_delta','phot',decay=False)

in_spec_elec.rs = start_rs
in_spec_phot.rs = start_rs
in_spec_elec.switch_spec_type('N')
in_spec_phot.switch_spec_type('N')
\end{lstlisting}
\end{minipage}
\end{center}

Setting \texttt{start\_rs} in the injection spectra ensures that \DH will start running from this redshift; this is efficient as it avoids the need to re-compute the evolution from high redshifts in the absence of energy injection. However, by default \DH does not initialize the temperature and ionization levels in a way that includes the reionization model. This can have large unphysical effects on the inferred spectral distortion arising from low redshifts. To avoid this issue, we explicitly initialize \DH to the temperature and ionization levels we would have obtained at the redshift \texttt{start\_rs}, using the \texttt{init\_cond} option, for both the runs with energy injection and the baseline (no energy injection) runs to which they are compared. To obtain the initial ionization and temperature values at a given redshift step, we use the output from a \DH run started from $1+z=3000$ with no (or negligible) energy injection.

With these inputs obtained, we loop over the starting redshift and energy of injection and run the following command:
\begin{center}
\begin{minipage}{0.5\linewidth}
\begin{lstlisting}[style=python]
data = main.evolve(
    in_spec_elec=in_spec_elec,
    in_spec_phot=in_spec_phot,
    rate_func_N=rate_func_N,
    rate_func_eng=rate_func_eng,
    init_cond=init_cond,
    high_rs=1.555e3, end_rs=4,
    coarsen_factor=cf, rtol=1e-6,
    nmax=200, iterations=2,
    distort=True, fexc_switch=True,
    reprocess_distortion=True, elec_method='new',
    reion_method='Puchwein', heat_switch=True,
    reion_switch=True, helium_TLA=False,
    exclude_y=True
)
\end{lstlisting}
\end{minipage}
\end{center}
We tested the effect of modifying \texttt{nmax} and \texttt{iterations} and found that they were minimal. \texttt{nmax} describes the number of hydrogen atomic levels included in the multi-level atom analysis, and Ref.~\cite{Liu:2023fgu} found that \texttt{nmax}=200 was required to obtain accurate results for the baseline evolution in the absence of energy injection; we found that the distortion sourced by energy injection was usually already quite well-converged at \texttt{nmax}=10, but used \texttt{nmax}=200 to generate the lookup table out of caution. The distortion is computed perturbatively and \texttt{iterations} describes the number of times the computation is iterated to achieve convergence; we found the distortion due to energy injection was typically already well-converged on the first iteration, but keeping a second iteration allowed us to test for failure to converge.  The other options are standard choices in \DH, with the exception of \texttt{exclude\_y}, which is a new option for this analysis and has the effect of removing the $y$-distortion from the tracked spectral distortion.

We found that at low redshifts ($4 \lesssim 1 + z \lesssim 7$), when the Puchwein reionization history implies there is essentially no neutral hydrogen present, it is important to properly include ionization on neutral helium; this can be done (and was done in generating our transfer functions for $1 + z_\text{inj} < 7$) by adding the command \texttt{compute\_fs\_method='He'} to the list above.

%%%%%%%%%%%%%%%%%%%%%%%%%%
\subsection{Non-$y$ table}

The \texttt{data} output from running \texttt{main.evolve} contains (for each iteration) a field named \texttt{distortion}, which stores the final observed spectral distortion in the present day. \texttt{distortion} is an example of the \texttt{Spectrum} class defined in \DH, and encodes the $dN/dE$ spectrum of the distortion as well as the abscissa $E$ and redshift $1+z$ associated with the distortion. By default the version of \DH we use employs 2000 energy bins for the spectral distortion output. 
This distortion still contains a Standard Model contribution, which we remove by subtracting the matching run with $\epsilon=10^{-20}$.  In the linear regime the remainder is proportional to $\epsilon$, and dividing by $\epsilon$ gives the present-day photon spectrum per injection event per baryon, $\frac{d\bar{N}_\gamma}{dE_0}(z_\mathrm{inj},E_\mathrm{inj})$, which is (up to normalization factors) the quantity that we store in the lookup table, together with the energy (i.e.~frequency) abscissa.

Specifically, we define the lookup table entries for species $\ell$ as:
\begin{equation} 
    T^{(\ell)}(E_0, z_\text{inj}, E_\text{inj}) \equiv  \frac{h c e}{4\pi} E_0 \frac{d\bar{N}_\gamma}{dE_0}(z_\text{inj}, E_\text{inj}). 
    \label{eq:transfer}
\end{equation}
where the numerical values are stored in units of $10^{10}$ cm$^3$ Jy/sr. \CLASS stores spectral distortions in units of Jy/sr; the prefactor of $10^{10}$ is chosen so that the largest numbers we store are $\mathcal{O}(100)$. 

The baseline \DH outputs use the default units in the \texttt{physics} module of \DH. The abscissa $E_0$ are initially recorded in eV; we convert to GHz for the lookup table. The factor $h c e$ (here $h=2\pi \hbar$) is evaluated in our \DH-based code in units of J cm ($c$ has units of cm/s, $h$ has units of eV s, and $e$ converts from eV to J). To be as explicit as possible about the unit conversion for the table entries, note that 1 Jy/sr $= 10^{-26}$ W/Hz/m$^2$/sr $= 10^{-30}$ W/Hz/cm$^2$/sr, thus $10^{10}$ cm$^3$ Jy/sr = $10^{-20}$ J cm/sr. Thus we can equivalently write:
\begin{equation} 
    T(E_0, z_\text{inj}, E_\text{inj}) \equiv \left( 10^{10} \text{cm}^3 \text{Jy/sr} \right) 10^{20} \frac{h c e}{  \text{J cm}} \frac{\text{sr}}{4\pi} \frac{d\bar{N}_\gamma}{d\ln E_0}(z_\text{inj}, E_\text{inj}).
\end{equation}
Consequently, to obtain the numerical results in the lookup table (in units of $\left( 10^{10} \text{cm}^3 \text{Jy/sr} \right)$) we take the numerical result for $(h c e /4\pi) d\tilde{N}_\gamma/d\ln E_0$ (implicitly in J cm/sr) and multiply by $10^{20}$ to convert to the desired units of $10^{10}$ cm$^3$ Jy/sr.

%%%%%%%%%%%%%%%%%%%%%%%%%%%%%%
\subsection{Deposition tables}

The same runs used to generate the transfer functions described above also regenerate the deposition tables $T_{c,ijk}^\text{species}$ of the \DarkAges module of \CLASS~\cite{Stocker:2018avm}, where $c$ labels the channel (hydrogen and helium ionization, heating, Lyman-$\alpha$ excitation, and continuum photons), ``species'' the injected particles, $i$ the deposition redshift, $j$ the initial energy, and $k$ the injection redshift.  Each entry is the energy deposited into channel $c$ during step $i$ divided by the injected energy, that is, $T_c^{(\ell)}$ of Eq.~\eqref{eq:master_fc} integrated over that step.
The \texttt{data} object returned by \texttt{main.evolve} also encodes a series of ``$f$'' arrays, with an element for each redshift, labeled by the various deposition channels `H ion', `heat', `He ion', `cont' and `Lya' (corresponding to the $c$ channel label mentioned above). \DH defines each $f$ as the rate of energy deposition (per volume per time) into the given channel during that timestep, normalized to the rate of energy injection (per volume per time) during that timestep. This denominator quantity ($dE/dV/dt$) is encoded in \texttt{rate\_func\_eng}. For cases like ours where the energy injection is confined to an initial timestep, this baseline definition does not make sense; instead, we have chosen an alternate definition of \texttt{rate\_func\_eng} so that the $f$ quantities computed by \DH correspond to the elements of $T_{c,ijk}^\text{species}$.

Specifically, as discussed previously, we had \DH replace $dE/dV/dt$ injected during the deposition timestep with \texttt{rate\_func\_eng}$=\epsilon (2 m_\text{DM})n_B(z)/\Delta t(z)$, where $2 m_\text{DM}$ is the total injected energy per injection event, $\epsilon$ denotes the \texttt{epsilon} energy-injection parameter discussed earlier, $n_B(z) = n_{B,0} (1+z)^3$ is the baryon density at the redshift of the timestep and $n_{B,0}$ is the cosmological baryon density today, and $\Delta t(z) = \texttt{cf} \times d\ln(1+z)/H(z)$ is the time interval corresponding to the (coarsened) redshift step relevant for deposition.

Consequently, the $f_c(z)$ functions (stored in the `$f$' arrays) that \DH reports from these runs are actually given by:
\begin{align} f_c(z) & = \frac{(dE/dV/dt)_{\text{dep},c}}{(2 m_\text{DM}) \epsilon n_B(z)/\Delta t(z)} \nonumber \\
& = \frac{(dE/dV/dt)_{\text{dep},c} \Delta t(z) / n_B(z)}{(2 m_\text{DM}) \epsilon} \end{align}
and we see the numerator is the total energy per baryon deposited into channel $c$ over the timestep, whereas the denominator is the total energy injected per baryon (recalling that $\epsilon$ is the number of injection events per baryon in the injection timestep). This is exactly the definition of the entries of $T^\text{species}_{c,ijk}$.

The only subtlety here is that the timesteps for deposition are much finer than the timesteps for energy injection in our default setup, whereas in the \DarkAges module they are identical. This is easily fixed by summing up the deposition fractions corresponding to the finer bins. For each injection redshift $z_\text{inj}$, we define a bin that extends half way to the next higher and lower injection redshifts (in log space); for each such bin, we sum up the energy deposition from all the \DH timesteps falling within that bin.

%%%%%%%%%%%%%%%%%%%%%%%%%%%%%%%%%%%%%%%%%%%%%%%%%%%%%%%%
\section{Using the lookup table for spectral distortions}
\label{app:lookup_use}
%%%%%%%%%%%%%%%%%%%%%%%%%%%%%%%%%%%%%%%%%%%%%%%%%%%%%%%%

 Suppose we now have some distribution of  particles over injection energy and injection redshift, and we wish to compute the overall non-$y$ spectral distortion, assuming linearity. Let $\frac{d\bar{N}_\ell}{dE}(E_\text{inj},z_\text{inj})$ be the differential spectrum of pairs of species $\ell$ with energy $E$ per particle-injecting event, and let $\frac{dR}{dV dt}(z_\text{inj})$ describe the rate $R$ of such injection events per unit volume per unit time. 

Then the contribution from species $\ell$ to the full non-$y$ spectral distortion from \DH [which is the same as Eq.~\eqref{eq:master_sd}, but recast using Eq.~\eqref{eq:transfer}] will be given by:
\begin{align} E_0 \frac{dN_\gamma}{dE_0 dV_0} & = \sum_\ell \int^\infty_0 \frac{d\ln(1+z)}{H(z)} \frac{1}{(1+z)^3} \left(\frac{dR}{dV dt}(z) \right) \int^{E_\text{max}}_0 dE \left( E_0 \frac{d\bar{N}_\gamma}{dE_0}(E,z) \right) \left(\frac{d\bar{N}_\ell}{dE}(E,z) \right). \label{eq:tfintegral} \nonumber \\
\Delta I^{\text{non}-y}  & = \frac{h c e}{4\pi} E_0 \frac{dN_\gamma}{dE_0 dV_0} \rightarrow \sum_\ell \sum_{z_\text{inj}}  \frac{\Delta\ln(1+z_\text{inj})}{H(z_\text{inj})(1+z_\text{inj})^3} \frac{dR}{dV dt}(z_\text{inj})  \times \sum_{E_\text{inj}} T^{(\ell)}(E_0, z_\text{inj}, E_\text{inj}) \Delta E_\text{inj} \frac{d\bar{N}_\ell}{dE_\text{inj}}(E_\text{inj},z_\text{inj}) \end{align}
where in the second line we have discretized the integral. We neglect contributions to this integral from $1 + z > 3000$ (and in the baseline case, for $1 + z < 4$; these contributions can be added using the technology of \citetalias{paperI}). Future work could seek to include the non-thermal distortion from higher redshifts, e.g.~following the work of Ref.~\cite{Acharya:2018iwh}.

Here the factor of $(1+z)^{-3}$ in the integrand converts between $V$ and $V_0$, assuming that we track a fixed comoving volume over time (equivalently, this term accounts for the  dilution of injected photons with redshift). We see that the LHS will track the units of $T(E_0,z_\text{inj},E_\text{inj})$, which as we have discussed above are $10^{10}$ cm$^3$ Jy/sr; provided the volume units in $dR/dV/dt$ are expressed in cm$^3$, we can simply multiply the result by $10^{10}$ to obtain the distortion in Jy/sr.

In particular, for decaying DM, we have $\frac{dR}{dV dt} = f_\chi(\rho_\text{DM,0}/m_\text{DM}) (1+z)^3 e^{-t(z)/\tau}/\tau$, with $f_\chi$ the fraction of decaying dark matter at initial time, while for annihilation (of Majorana DM) we have $\frac{dR}{dV dt} = (\rho_\text{DM,0}/m_\text{DM})^2 (1+z)^6 \langle \sigma v\rangle/2$, where $\rho_\text{DM,0}$ is the DM density today (with the option to include a boost factor from structure formation~\cite{Liu:2016cnk,Liu:2019bbm}). Where we furthermore can treat the energy spectrum per decay/annihilation as a delta-function injection of some particle species, then for decay we have $\frac{d\bar{N}}{dE}(E,z) = \delta(E - m_\text{DM}/2)$, and for annihilation $\frac{d\bar{N}}{dE}(E,z) = \delta(E - m_\text{DM})$ (note that we want the differential spectrum of pairs, not particles). When discretized, these spectra will simply replace $\Delta E_\text{inj} \frac{d\bar{N}}{dE_\text{inj}}(E_\text{inj},z_\text{inj})$ with 1, while picking out the appropriate term in the sum over $E_\text{inj}$.

%%%%%%%%%%%%%%%%%%%%%%%%%%%%%%%%%%%%%%%%%%%%%%%%%%%%%%%%
\section{Additional tests of linearity and numerical stability}
\label{app:linearity-tests}
%%%%%%%%%%%%%%%%%%%%%%%%%%%%%%%%%%%%%%%%%%%%%%%%%%%%%%%%

\begin{figure*}
   \centering
    \includegraphics[width=\textwidth]{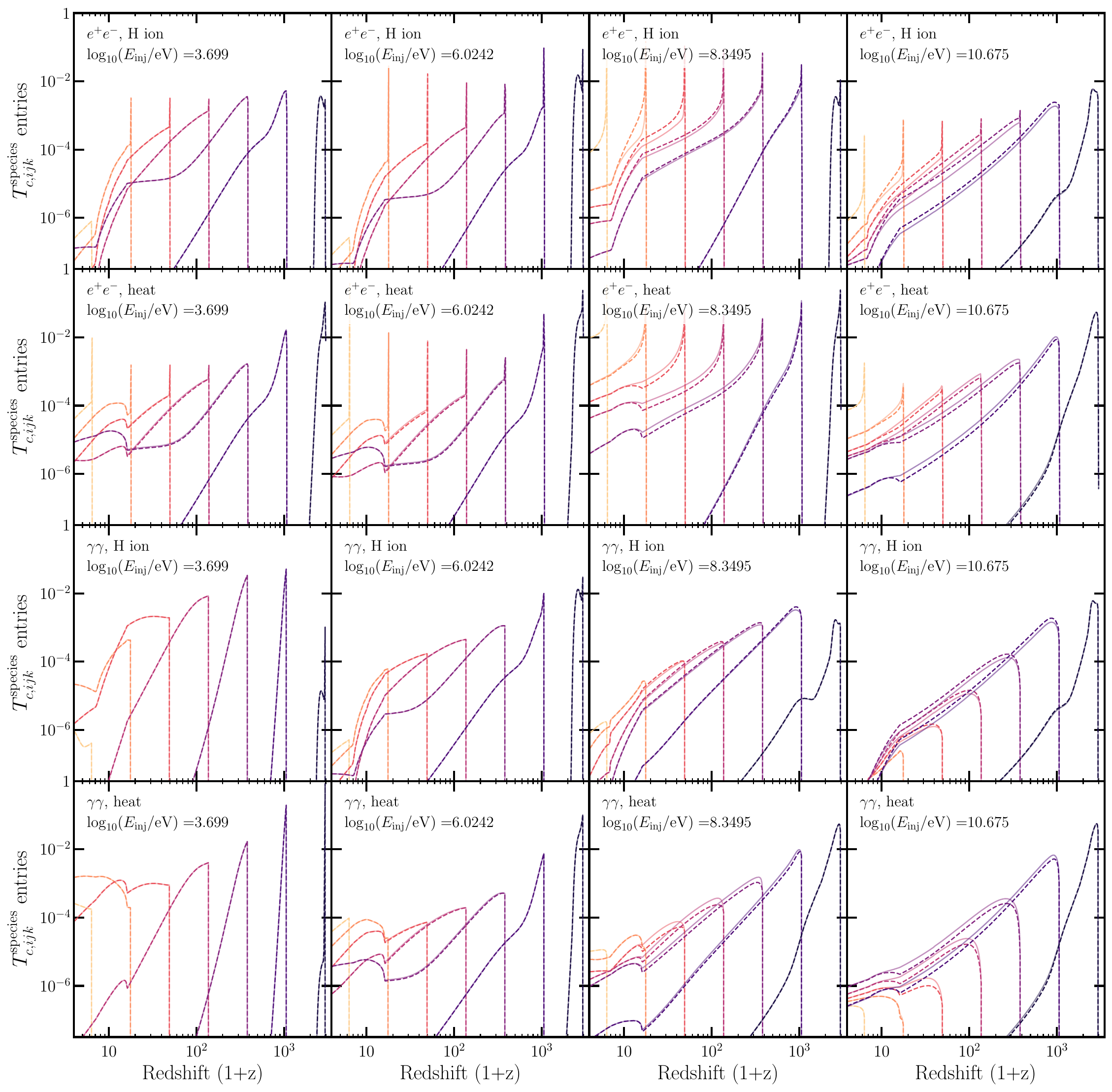}
    \caption{Results for example individual elements of the $T^\text{species}_{c,ijk}$ matrix, computed with $\epsilon=10^{-7}$ (solid lines) and $\epsilon=10^{-8}$ (dashed lines). Each plot shows results for seven different redshifts of injection. The {\it first} and {\it second} rows correspond to injection of $e^+ e^-$ pairs, while the {\it third} and {\it fourth} rows correspond to injection of photons. The {\it first} and {\it third} rows describe power injected into the hydrogen ionization channel ($c=$`H ion') while the {\it second} and {\it fourth} rows describe power into heating ($c=$`heat'). We choose these two channels to demonstrate as they are the most relevant to the computation of the $y$-distortion. From left to right, the four columns correspond to injected particle kinetic energies of 5 keV, 1.06 MeV, 224 MeV, and 47.3 GeV. We observe stability with respect to changing $\epsilon$ by an order of magnitude in all cases.
	}
    \label{fig:linearity_fs}
\end{figure*}

We show in Fig.~\ref{fig:linearity_fs} the entries for the $T^\text{species}_{c,ijk}$ transfer function matrix, extracted using input injections normalized with $\epsilon=10^{-7}$ (our default choice) and $\epsilon=10^{-8}$, in order to test for linearity for this transfer function. To the degree that the problem is linear for energy deposited into heating and ionization at the relevant redshifts (i.e.~backreaction effects are small), we expect the results to coincide and to be a good approximation to the result for arbitrarily small injections. Note that these results are computed using the default Puchwein reionization model in \DH. The effects of backreaction are visible in the figure, but generally small for this range of $\epsilon$.

We show in Figs.~\ref{fig:linearity_nony_phot}-\ref{fig:linearity_nony_elec} similar results for the transfer function for non-$y$ spectral distortion arising from particle injections, based on injections normalized with $\epsilon=10^{-7}$ and $\epsilon=10^{-8}$. We observe the stability with respect to varying $\epsilon$ is generally good; the only substantial relative discrepancies occur when the distortion is small and noisy, or else at very high frequencies.

\begin{figure*}
    \centering
    \includegraphics[width=0.8\textwidth]{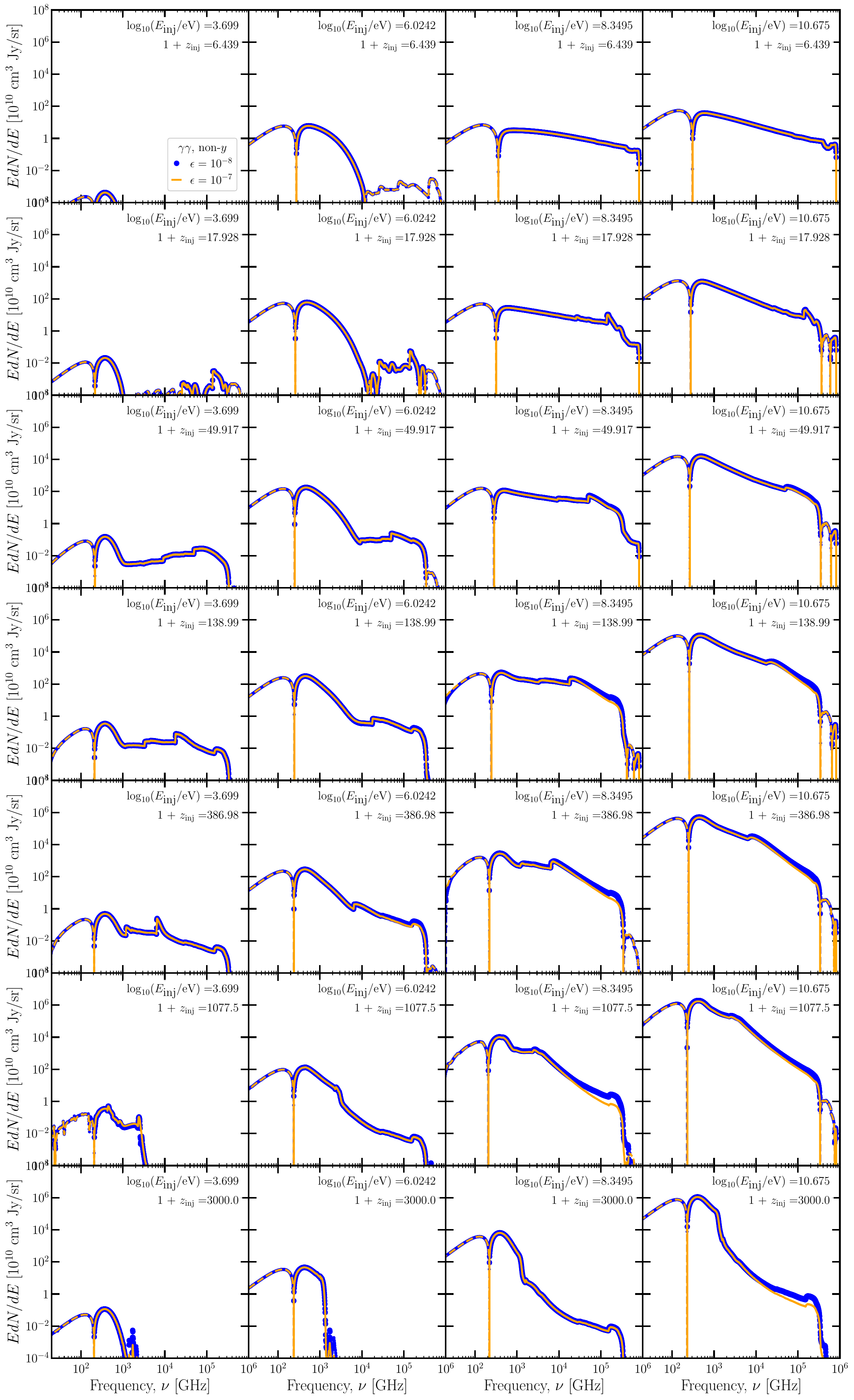}
    \caption{Elements of the non-$y$ spectral distortion transfer function for injected photons, computed with $\epsilon=10^{-7}$ (orange lines) and $\epsilon=10^{-8}$ (blue dots). Dashed orange lines and small blue dots indicate where the distortion is negative. Rows correspond to different redshifts of injection, while columns denote different energies of injection. 
	}
    \label{fig:linearity_nony_phot}
\end{figure*}

\begin{figure*}
    \centering
    \includegraphics[width=0.8\textwidth]{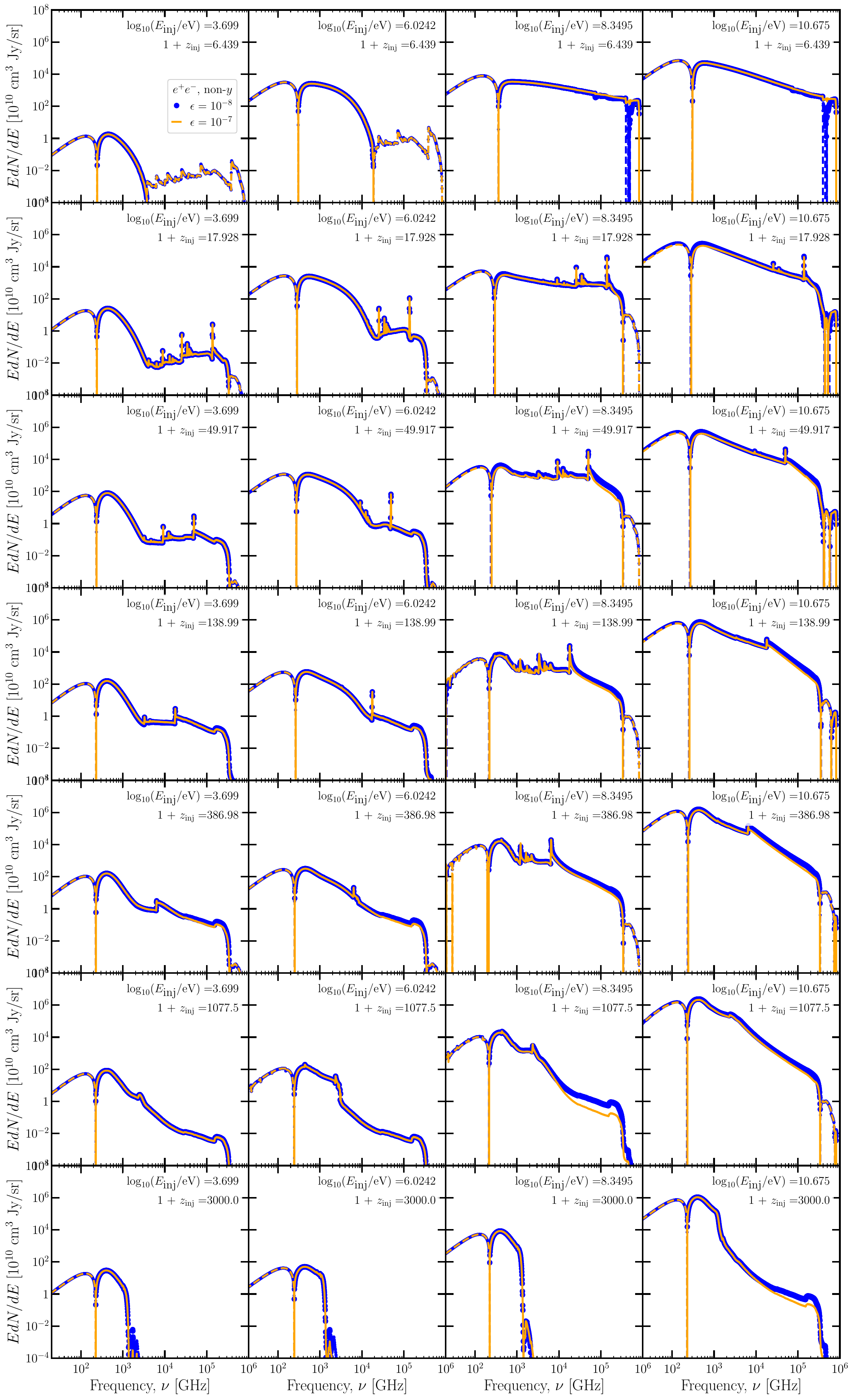}
    \caption{Elements of the non-$y$ spectral distortion transfer function for injected $e^+ e^-$ pairs, computed with $\epsilon=10^{-7}$ (orange lines) and $\epsilon=10^{-8}$ (blue dots). Dashed orange lines and small blue dots indicate where the distortion is negative. Rows correspond to different redshifts of injection, while columns denote different energies of injection. 
	}
    \label{fig:linearity_nony_elec}
\end{figure*}

In Fig.~\ref{fig:variations}, we show the effect on the non-$y$ spectral distortion of turning on or off the \texttt{reprocess\_distortion}, \texttt{backreaction}, \texttt{helium\_TLA} and \texttt{reion\_switch} options in \DH. We use an illustrative example case of 400 MeV DM decaying to $e^+ e^-$ pairs, so that each particle is injected with a total energy of $200$~MeV, with a lifetime of $\tau=1.2\times 10^{25}$ s. We find that the effect of turning the \texttt{reprocess\_distortion} option on or off is negligible (this option accounts for whether the spectral distortion is self-consistently included in the multi-level atom evolution, as described in more detail in Ref.~\cite{Liu:2023fgu}); however, the others have an impact. Note that turning off the \texttt{backreaction} option in \DH means that the tables for the high-energy part of the secondary particle cascade (including the non-$y$ distortion) are evaluated assuming a universe without reionization, as well as neglecting the impact of prior ionization and heating, even if \texttt{reion\_switch} is set to True. For this reason, when backreaction is turned off, the impact of reionization is reduced in an unphysical way (we see this in the similarity of the blue and purple curves in Fig.~\ref{fig:variations}), and {\it backreaction should always be turned on for reliable spectral distortion results}. The case with no backreaction and no reionization does however demonstrate the extreme scenario where the universe never reionizes at all (the ionization and temperature simply continue to fall with the expansion of the universe, as they would do in the absence of any astrophysical or exotic energy injection), and demonstrates that even in this case, the modification to the spectral distortion is only at the $\mathcal{O}(1)$ level at the most relevant frequencies. When backreaction is turned on, the impact of turning off reionization on the spectral distortion is still visible (magenta line), but is mitigated to some degree (compared to the case with no reionization and no backreaction) by the presence of additional ionization and heating from the exotic energy injection. Our expectation is that any reasonable modification to the ionization history will induce a change in the non-$y$ spectral distortion that is substantially smaller than the difference the cases with the Puchwein reionization model (peach) or no reionization model (magenta) once backreaction is included).

Turning on the helium TLA option, in contrast to the other options here, leads to a much noisier result in this example; where the result is not noisy, it agrees well with the baseline result (corresponding to our standard options). For this reason we have chosen not to use the \texttt{helium\_TLA} option in generating our lookup tables for exotic energy injection. However, we do use it in the full-interface comparison to the fast-interface result, so the small residual differences between the two pipelines include the impact of this change.

\begin{figure*}
    \centering
    \includegraphics[width=0.48\textwidth]{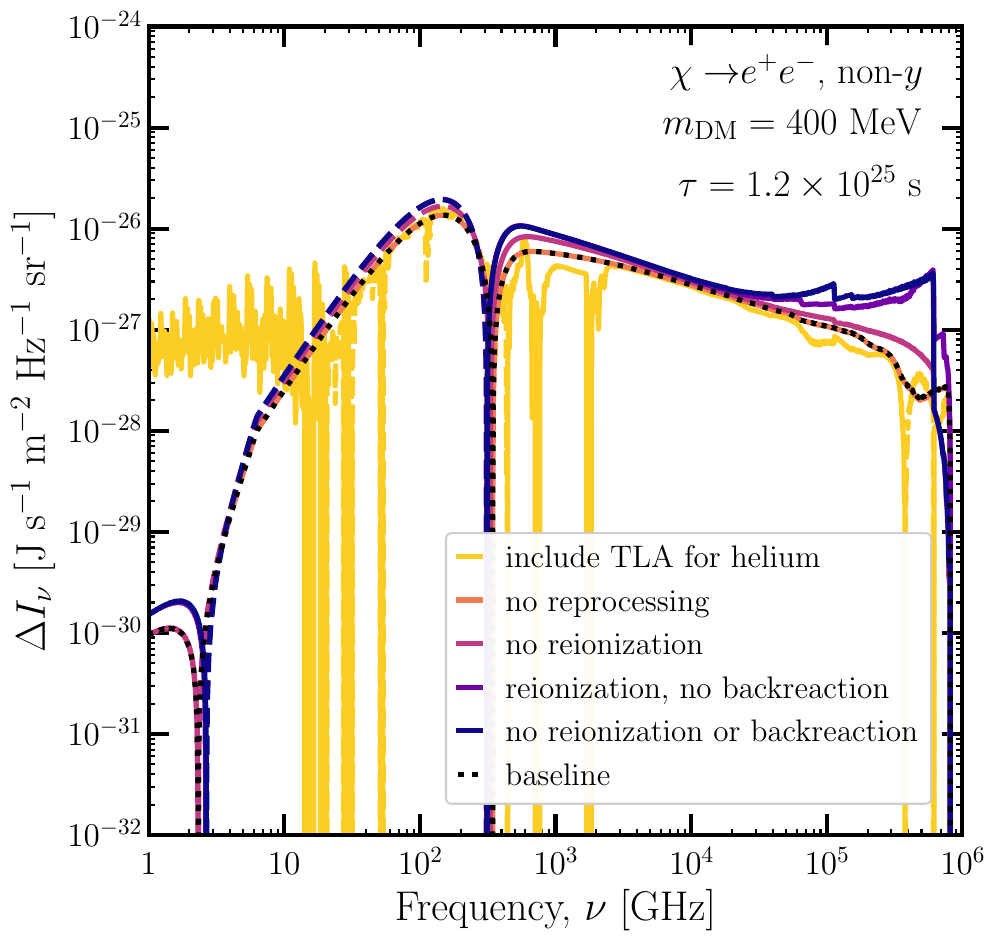}
    \caption{The non-$y$ spectral distortion induced by 400 MeV DM decaying to $e^+ e^-$ pairs, for a range of variations of the \DH options; see text for details. The ``baseline'' dotted black curve corresponds to our standard set of options for generating the transfer functions, and overlaps closely with the ``no reprocessing'' line (corresponding to turning off the \texttt{reprocess\_distortion} option).
    }
    \label{fig:variations}
\end{figure*}

%%%%%%%%%%%%%%%%%%%%%%%%%%%%%%%%%%%%%%%%%%%%%%%%%%%%%%%%
\section{Dependence on the reionization treatment}
\label{app:reionization-consistency}
%%%%%%%%%%%%%%%%%%%%%%%%%%%%%%%%%%%%%%%%%%%%%%%%%%%%%%%%

The transfer functions used by the fast interface were generated with the Puchwein reionization history, and our production validation therefore uses the same reionization model in both the fast and full-\DH calculations.  Real data analyses, however, usually rely on the tanh parametrization of reionization implemented by default in \CLASS, which allows the optical depth $\tau_\mathrm{reio}$ to vary freely but may introduce some level of error in the predicted distortion.  To assess the sensitivity of the comparison to this background choice, we consider two additional configurations: stellar reionization omitted from both calculations, and the fast pipeline run on the tanh history at the optical depth of the full calculation.  In both cases the fast pipeline still uses the standard transfer functions derived with the Puchwein history; only the evolution of the ionization fraction and of the matter temperature in \CLASS is modified.  The comparison without reionization separates the differences associated with the assumed low-redshift ionization history from those intrinsic to the transfer-function approximation, while the tanh configuration quantifies the error made in a realistic data analysis.

Figure~\ref{fig:reio_ee02_comparison} shows the three configurations for the cleanest large-signal decay benchmark, $m_\chi=1.7$~MeV and $\tau_\chi=2\times10^{24}$~s.  When stellar reionization is omitted, the projection of the fast spectrum onto the full-\DH spectrum over the FOSSIL band, $\langle\Delta I_\mathrm{fast},\Delta I_\mathrm{full}\rangle/\langle\Delta I_\mathrm{full},\Delta I_\mathrm{full}\rangle$ with the scalar product summed over $50$--$1985$~GHz, is $0.68$, and the median relative difference over the frequencies where the signal exceeds $5\%$ of its maximum in the band is $\sim30\%$.  The corresponding values with the Puchwein history included in both calculations are $1.01$ and $\sim2\%$.  For this benchmark, the comparison demonstrates that the low-redshift background ionization history controls most of the amplitude difference and that the transfer-function approximation closely recovers the full calculation on the background used to construct the tables.

\begin{figure*}[b]
    \centering
    \includegraphics[width=0.9\textwidth]{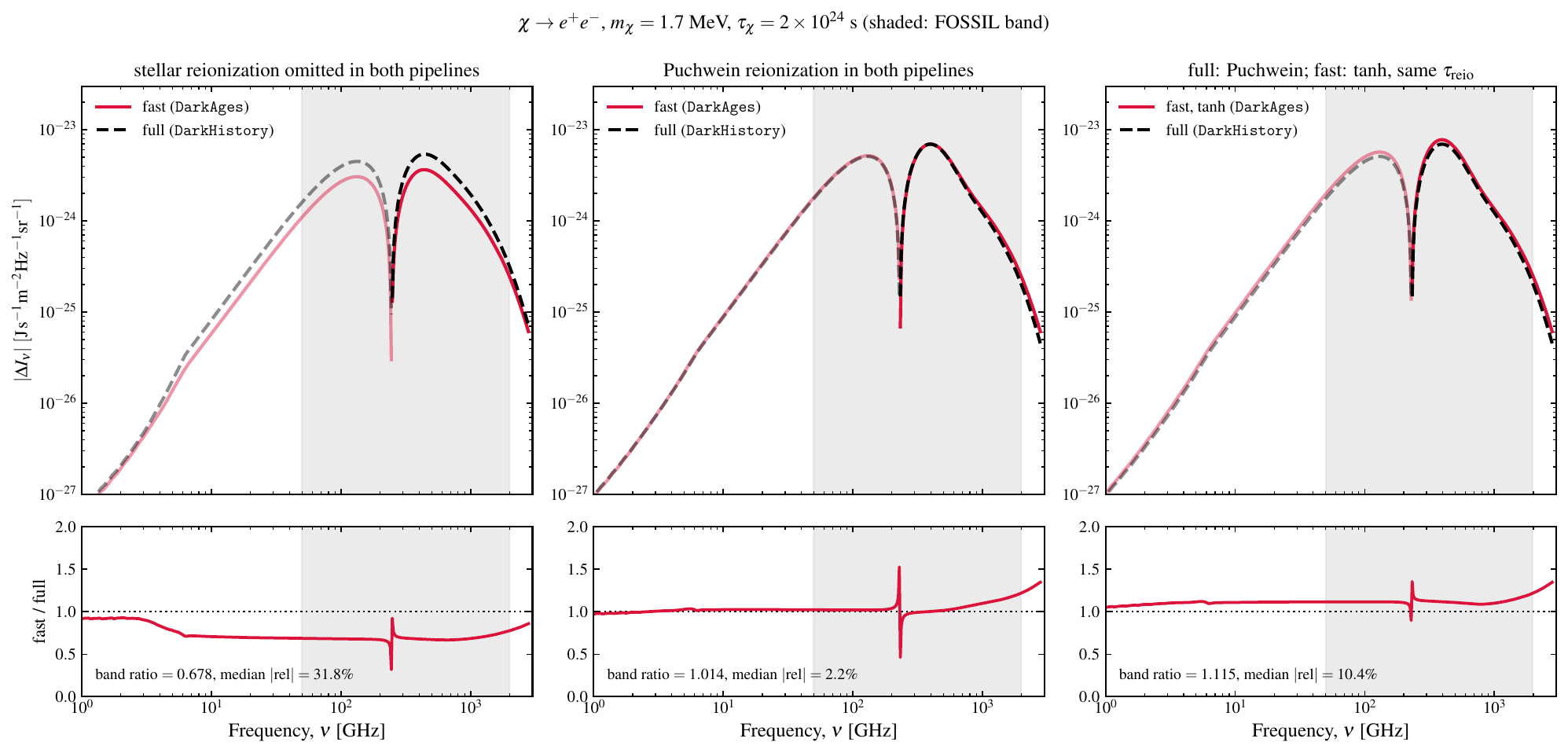}
    \caption{Fast and full-\DH spectral distortions for $\chi\to e^+e^-$ with $m_\chi=1.7$~MeV and $\tau_\chi=2\times10^{24}$~s, computed without reionization (left), with the Puchwein reionization history in both pipelines (middle), and with the Puchwein history in the full calculation and the tanh history at the same optical depth in the fast one (right).  The upper panels show $|\Delta I_\nu|$; lower-opacity segments have negative $\Delta I_\nu$.  The lower panels show the pointwise fast/full ratio.  Gray shading marks the 50--1985~GHz FOSSIL band.  The band projection ratio is $0.68$ without reionization, $1.01$ with the Puchwein history, and $1.12$ with the tanh history in the fast pipeline.
    }
    \label{fig:reio_ee02_comparison}
\end{figure*}

The thermal histories in Fig.~\ref{fig:thermo_ee02} explain the difference between the two configurations.  When stellar reionization is omitted, the fast solution remains at $x_e\simeq0.12$ below $z\simeq6$, whereas the full-\DH solution rises toward a reionized plasma.  The matter temperature continues to evolve in both cases, so this behavior is not a frozen thermodynamic integration; it reflects how the two treatments partition deposited energy between ionization and heating on this background.  Since the exact heating distortion is sourced by $x_e(T_m-T_{\rm CMB})$, the lower electron fraction directly reduces the fast $y$ contribution.  With the Puchwein history included in both pipelines, their ionization histories and the corresponding $y$ source track one another closely.  As shown by the systematic scan in Sec.~\ref{sec:results}, the full spectra agree within $\sim4\%$ for all electron-decay benchmarks, while the largest remaining differences arise in the exotic $y$ distortion of photon decay.

The right column of Fig.~\ref{fig:reio_ee02_comparison} replaces the Puchwein history of the fast pipeline by the tanh parametrization used by default in \CLASS, at the optical depth of the full calculation, $\tau_\mathrm{reio}\simeq0.1$.  Importantly, the tanh model in \CLASS does not include astrophysical heating terms in the IGM temperature, and one might worry that this will lead to a significant error in the $y$ distortion.  We illustrate the resulting differences in the temperature and ionization histories in the right column of Fig.~\ref{fig:thermo_ee02}.  Above $z\simeq15$, photoheating is negligible and the two histories coincide.  Below, the tanh parametrization leads to a sharper reionization when it takes over from the ionization by the exotic injection, and the absence of astrophysical heating changes the matter temperature by up to $\sim50\%$ over $5\lesssim z\lesssim15$.  At lower redshift, the heating by the decay dominates and the two histories coincide again.  Consequently, the band projection ratio becomes $1.12$ and the median relative difference $\sim10\%$, which is reasonable.  The astrophysical contribution to $y$ can moreover easily be corrected by including a late-time $y$ distortion $y_\mathrm{late}$ as an additional parameter, either fixed or varied, to reproduce the impact of the Puchwein history on $y$.  This is done in our mock analyses presented in \citetalias{paperIII}.

\clearpage

\begin{figure*}[t]
    \centering
    \includegraphics[width=0.90\textwidth]{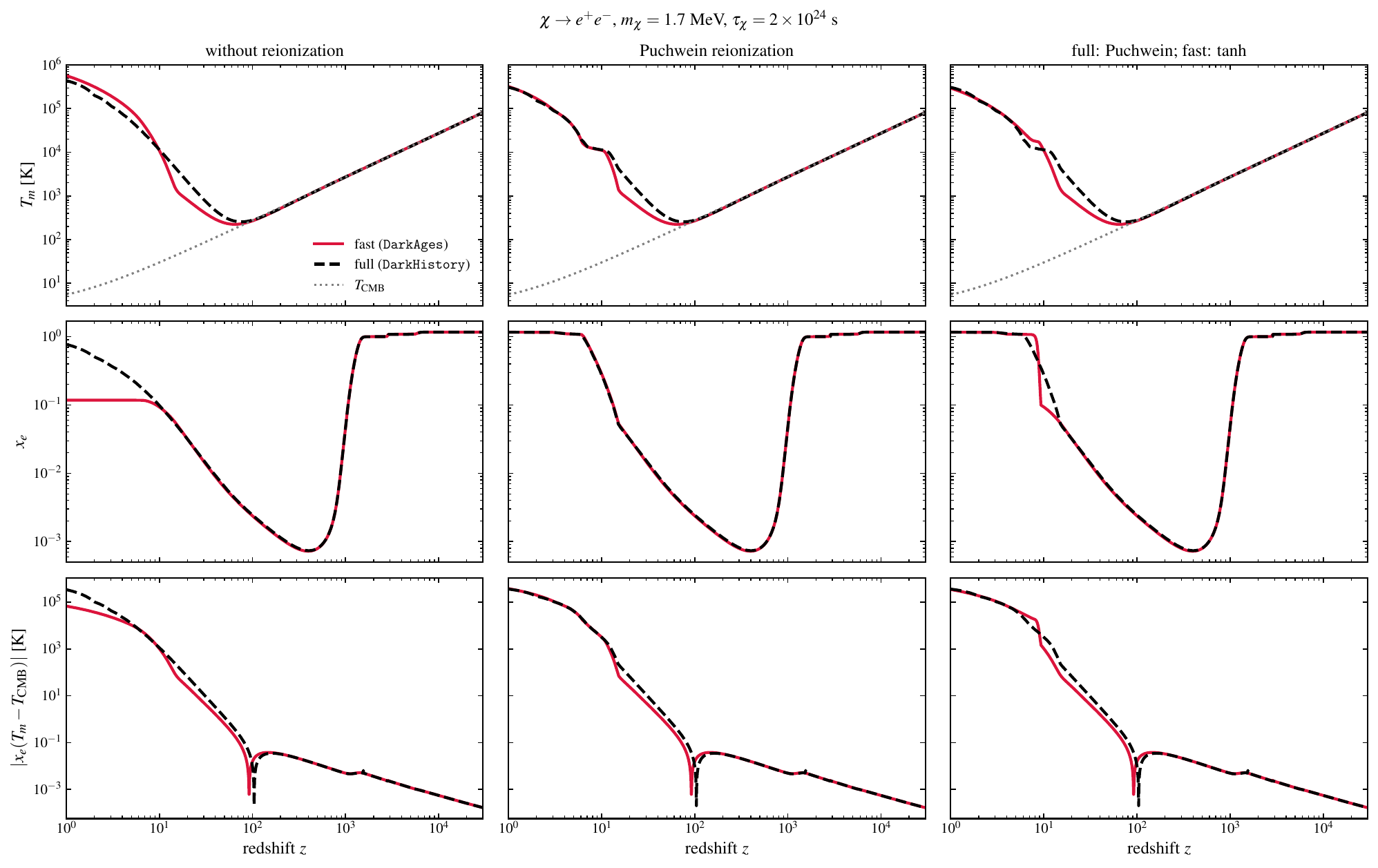}
    \caption{Matter temperature (top), free-electron fraction (middle), and the magnitude of the exact-$y$ source combination $x_e(T_m-T_{\rm CMB})$ (bottom) for the benchmark of Fig.~\ref{fig:reio_ee02_comparison}.  Red solid lines show the fast pipeline and black dashed lines the full-\DH calculation.  The gray dotted line in the upper panels is $T_{\rm CMB}(z)$.  The left column omits reionization and shows the resulting low-redshift plateau in the fast $x_e$ history; the center column uses the Puchwein history in both calculations; the right column shows the effect of using the Puchwein model for the full calculation and the tanh model for the fast calculation. Thus we expect the errors induced by using the tanh model for the fast calculation to be modest.}
    \label{fig:thermo_ee02}
\end{figure*}

%%%%%%%%%%%%%%%%%%%%%%%%%%%%%%%%%%%%%%%%%%%%%%%%%%%%%%%%
\section{Tutorial}
\label{app:tutorial}
%%%%%%%%%%%%%%%%%%%%%%%%%%%%%%%%%%%%%%%%%%%%%%%%%%%%%%%%

In this appendix, we provide the reader with instructions on how to run our updated version of \ExoCLASS.
After installing \textsc{ExoCLASS-DH} \githubmaster, one must also install the \texttt{CLASS\_interface} branch of \textsc{DarkHistory} inside of the \texttt{DH\_interface/} directory.
Then, just as in \CLASS, the interfaced codes can be run by providing the proper options in a \texttt{.ini} file and running in the terminal
\begin{equation}
    \texttt{./class <file\_name>.ini} .
\end{equation}
All parameters unrelated to exotic energy injection work just as before.

When either running the full or fast interface, the following options must be set to include the effects of exotic energy injection.
If studying annihilating dark matter (note that we have only implemented s-wave annihilation), the following options are required:
\begin{itemize}
    \item \texttt{DM\_annihilation\_mass} : the dark matter particle mass in units of GeV.

    \item \texttt{DM\_annihilation\_cross\_section} : the thermally averaged cross section in units of cm$^3$ s$^{-1}$.
    
    \item \texttt{injected\_particle\_spectra} : the primary channel for annihilation. Set to \texttt{phot\_delta} for annihilation into a pair of photons or \texttt{elec\_delta} for $e^+ e^-$.
\end{itemize}

If studying decaying dark matter, the following options are required:
\begin{itemize}
    \item \texttt{DM\_decay\_fraction} : the fraction of dark matter that undergoes decay.
    
    \item \texttt{DM\_decay\_mass} : the dark matter particle mass in units of GeV.

    \item \texttt{DM\_decay\_Gamma} : the decay rate in units of s$^{-1}$.
    
    \item \texttt{injected\_particle\_spectra} : Same as for annihilation.
\end{itemize}

%%%%%%%%%%%%%%%%%%%%%%%%%%%
\subsection{Full interface}
%%%%%%%%%%%%%%%%%%%%%%%%%%%

To run \textsc{ExoCLASS-DH} with the full interface, one must indicate that the thermodynamics will be solved by \DH using the parameter
\begin{equation}
    \texttt{recombination = DarkHistory}
\end{equation}
in the \texttt{.ini} file.
Then one must choose whether to include \DH by calling it within \textsc{ExoCLASS-DH} or reading the outputs of \DH from a file: this can be set using the parameter
\begin{equation}
    \texttt{DarkHistory\_mode = \{call\_script, read\_from\_file\}} .
\end{equation}
Our tool is meant to be run in the \texttt{call\_script} mode; however, the second option may be useful for debugging purposes or providing more fine-grained control over the form of exotic energy injection being given to \textsc{ExoCLASS-DH}.
In either case, one must also provide the parameter \texttt{DH\_file\_name}: the outputs of \DH will either be saved to or read from a table at \texttt{DH\_interface/<DH\_file\_name>\_CLASSformat.txt}.  When \texttt{distort = yes}, the distortion is stored in \texttt{DH\_interface/<DH\_file\_name>\_distortions\_CLASSformat.txt}.

Note that \DH takes the full dark-matter density and neglects the depletion of decaying particles.  The full interface therefore requires \texttt{DM\_decay\_fraction = 1} or \texttt{DM\_annihilation\_fraction = 1}, and decay lifetimes longer than $100$ times the age of the Universe ($4.35\times10^{19}$~s); it stops with an error otherwise, so short-lived particles are not yet supported by the full interface.

Optional parameters controlling the \DH evolution:
\begin{itemize}
    \item \texttt{start\_rs}: value of $1+z$ at which the \DH evolution starts (default 3000).

    \item \texttt{end\_rs}: value of $1+z$ at which the \DH evolution ends (default 4); the subsequent evolution is described in \citetalias{paperI}.

    \item \texttt{high\_rs}: value of $1+z$ above which \DH holds the temperature and ionization histories at their standard values (1555 in our validation runs).  \CLASS then evolves them itself with the exotic injection, so the energy deposition should be specified as for the fast interface (\texttt{f\_eff\_type = DarkAges}, \texttt{DarkAges\_mode = built\_in}).

    \item \texttt{backreaction = \{yes, no\}}: whether the modified ionization and temperature histories feed back on the energy deposition.

    \item \texttt{helium\_TLA = \{yes, no\}}: whether helium is evolved with a three-level atom.

    \item \texttt{reion\_switch = \{yes, no\}} and \texttt{heat\_switch = \{yes, no\}}: whether \DH includes its reionization model and the associated photoheating; the \CLASS reionization should then be switched off (\texttt{reio\_parametrization = reio\_none}) to avoid applying reionization twice.

    \item \texttt{coarsen\_factor}: coarsening factor applied to the \DH transfer-function matrices (default 1; 16 in this work).

    \item \texttt{rtol} and \texttt{mxstep}: relative tolerance and maximum number of steps per integration point of the ODE solver (default \texttt{mxstep = 1000}).
\end{itemize}

Optional parameters controlling the spectral distortion:
\begin{itemize}
    \item \texttt{distort = \{yes, no\}}: whether \DH computes the spectral distortion.

    \item \texttt{nmax}: maximum principal quantum number of hydrogen tracked by the multi-level atom (default 10; 200 in this work).

    \item \texttt{iterations}: number of iterations of the multi-level-atom distortion calculation (default 1).

    \item \texttt{output\_sd\_at\_highz = yes}: passes the distortion computed by \CLASS above the handoff redshift \texttt{z\_output\_sd} (default 3000) to \DH as its initial condition.

    \item \texttt{DH\_init\_distort\_component = \{total, residual\}} and \texttt{DH\_include\_y\_distortion = \{yes, no\}}: whether \DH receives the full high-redshift spectrum or only its non-$y$ residual, and whether it adds its own $y$ source. This allows to use \DH to either compute the total distortion or solely the exotic non-heating residual. Note that only two combinations are accepted, and the code stops with an error otherwise, since mixed settings would double count or drop the thermal components.  The default, \texttt{total}, \texttt{yes}, and \texttt{add\_SD\_to\_CLASS = no}, is the ``total" mode of Fig.~\ref{fig:architecture} and of the validation runs of Sec.~\ref{sec:results}: \DH adds its own $y$ source and its output replaces the \CLASS spectrum.  With \texttt{residual} and \texttt{no}, \CLASS adds its thermal $g$, $y$, and $\mu$ components on the second pass (\texttt{add\_SD\_to\_CLASS = yes}); we use this ``residual" mode to decompose the exotic signal into its non-$y$ residual and $y$ components (e.g. for Figs.~\ref{fig:scan_validation_residual} and~\ref{fig:epsilon_summary}).
\end{itemize}

If running with \texttt{DarkHistory\_mode = read\_from\_file}, then one only needs to specify the parameters \texttt{DH\_file\_name} and \texttt{distort}.

%%%%%%%%%%%%%%%%%%%%%%%%%%%
\subsection{Fast interface}
%%%%%%%%%%%%%%%%%%%%%%%%%%%

In the fast interface, the only \DH inputs to \textsc{ExoCLASS-DH} are the transfer functions used to calculate the spectral distortions, which are described in Section~\ref{sec:fast}.
Hence, one can run the fast interface by setting \texttt{write\_distortions = yes} and \texttt{recombination != DarkHistory}, together with the following options:
\begin{itemize}
    \item \texttt{f\_eff\_type = DarkAges} and \texttt{DarkAges\_mode = built\_in}: compute the deposition with the \DarkAges module and the built-in, \DH-based transfer functions.

    \item \texttt{compute\_SD\_with\_DarkAges = yes}: compute the exotic non-$y$ residual from the lookup table of Sec.~\ref{sec:fast}.

    \item \texttt{add\_SD\_to\_CLASS = yes}: add this residual to the thermal spectrum computed by \CLASS.

    \item \texttt{include\_DH\_SMresidual\_distortions = yes}: add the standard-cosmology non-$y$ residual from a precomputed \DH run without injection.

    \item \texttt{lowz\_transfer\_mode = \{legacy, extend\}}: \texttt{legacy} uses only the tables covering $1+z\geq4$, while \texttt{extend} adds the low-redshift tables of \citetalias{paperI}; the latter is combined with \texttt{sd\_z\_min = 0.01}, the former with \texttt{sd\_z\_min = 3}.

    \item \texttt{exact\_y = yes} and \texttt{sd\_branching\_approx = sharp\_sharp}: the thermal $y$ and branching-ratio prescriptions of Sec.~\ref{sec:class_sd}.

    \item \texttt{sd\_z\_min}, \texttt{sd\_z\_max}, \texttt{sd\_z\_size}, \texttt{sd\_x\_size}: \CLASS precision parameters setting the redshift range and sampling of the distortion integral and the number of frequency points.

    \item \texttt{apply\_smoothing = yes} and \texttt{nbins\_smoothing}: smooth the tabulated residual in frequency over \texttt{nbins\_smoothing} bins.
\end{itemize}

The option to implement an astrophysical reionization model is included in \CLASS through \texttt{reio\_parametrization = reio\_stars}, with the tabulated photoionization and photoheating rates given by \texttt{reio\_stars\_photoion\_file} and \texttt{reio\_stars\_photoheat\_file}, and optionally \texttt{include\_reio\_stars\_cooling\_terms} and \texttt{include\_reio\_stars\_helium} (with \texttt{reio\_stars\_helium\_file}).
For example, one can use the tabulated rates from Ref.~\cite{Puchwein:2018arm}, which are included in \textsc{ExoCLASS-DH}.

%%%%%%%%%%%%%%%%%%%%%%%%%%%%%%%%%%%%%%%%%%%%%%%%%%%%%%%%%%%%%%%%%
%%%%%%%%%%%%%%%%%%%%%%%%%%%%%%%%%%%%%%%%%%%%%%%%%%%%%%%%%%%%%%%%%
\end{widetext}
\bibliography{references}
\end{document}